\documentclass[11pt]{article}
\usepackage[T1]{fontenc}
\usepackage{lmodern}
\usepackage[top=1in, bottom=1in, left=1in, right=1in]{geometry}
\usepackage{amsmath,amssymb,amsthm}
\usepackage{tikz}
\usetikzlibrary{arrows.meta,decorations.pathreplacing}
\usepackage[hidelinks]{hyperref}
\usepackage{microtype}
\usepackage{mathtools}
\usepackage{needspace}
\usepackage{etoolbox}
\AtBeginEnvironment{theorem}{\Needspace{4\baselineskip}}
\AtBeginEnvironment{lemma}{\Needspace{4\baselineskip}}
\newtheorem{theorem}{Theorem}
\newtheorem{lemma}[theorem]{Lemma}
\newtheorem{observation}[theorem]{Observation}
\newtheorem{proposition}[theorem]{Proposition}
\theoremstyle{definition}
\newtheorem{definition}[theorem]{Definition}
\newtheorem{question}[theorem]{Question}
\newcommand{\cube}[1]{\{0,1\}^{#1}}
\newcommand{\cert}{\operatorname{cert}}
\newcommand{\N}{\mathbb{N}}
\newcommand{\alg}{\textsc{Alg}}
\newcommand{\construct}{\textsc{SampleUSO}}
\newcommand{\E}{\mathbb{E}}

\usepackage[dvipsnames]{xcolor}

\hypersetup{
  colorlinks=true,
  linkcolor=Violet,
  citecolor=Violet,
  urlcolor=Violet
}

\usepackage{float}
\floatstyle{ruled}
\newfloat{algorithm}{tbp}{loa}
\floatname{algorithm}{Algorithm}
\definecolor{annotation}{HTML}{60676D}
\newcommand{\kw}[1]{\textbf{#1}}
\newcommand{\aside}[1]{{\color{annotation}\small #1}}
\newcommand{\reference}[1]{\aside{(#1)}}
\newcounter{coderow}
\newlength{\codeindent}
\newlength{\codewidth}
\newcommand{\row}[4][]{%
  \setlength{\codewidth}{\dimexpr\linewidth-8.7mm-#2\codeindent\relax}%
  \noindent\refstepcounter{coderow}\if\relax\detokenize{#1}\relax\else\label{#1}\fi
  \makebox[5.5mm][r]{\color{annotation}\footnotesize\arabic{coderow}}%
  \hspace{3.2mm}\hspace*{#2\codeindent}%
  \parbox[t]{\codewidth}{\raggedright\hangindent=1.5em\hangafter=1\strut#3\if\relax\detokenize{#4}\relax\else\hspace{1.4em}#4\fi\strut}\par
}
\newcommand{\iorow}[2]{%
  \noindent\hspace{8.7mm}\parbox[t]{\dimexpr\linewidth-8.7mm\relax}{\raggedright\hangindent=1.5em\hangafter=1\strut\kw{#1} #2\strut}\par
}
\hypersetup{pdftitle={Finding the sink of an acyclic unique sink orientation takes superpolynomial time}}

\title{Finding the sink of an acyclic unique sink orientation\\ takes superpolynomial time}
\date{}

\author{
    Júlia Baligács\\
    {\small University of Oxford}
    \and
    Yann Disser\\
    {\small TU Darmstadt}
    \and
    Nils Mosis\\
    {\small TU Darmstadt}
}

\begin{document}
\maketitle

\begin{abstract}
    A unique sink orientation (USO) is an orientation of the edges of the hypercube such that every face has a unique sink.
    An acyclic USO (AUSO) additionally does not contain directed cycles.
    Szabó and Welzl (2001) %
    asked whether there is an algorithm that identifies the sink of every USO of dimension~$n$ with a number of queries polynomial in~$n$, where every query reveals the orientations of all incident edges to the queried vertex.
    By a well-known reduction of linear programming to USOs, %
    such an algorithm would yield a strongly polynomial combinatorial algorithm for linear programming, provided that the algorithm chooses each query in polynomial time.
    We answer the question of Szabó and Welzl negatively: 
    Every randomized algorithm needs a superpolynomial number of $n^{\Omega(\log n)}$ queries in expectation, even on AUSOs.
    The previously best known lower bounds %
    were $\Omega(n)$ for randomized and $\Omega(n^2/\log n)$ for deterministic algorithms.    
\end{abstract}

\section{Introduction}

Linear programming, i.e., minimizing a linear function subject to linear inequalities, is one of the most fundamental problems in optimization.
Khachiyan~\cite{Khachiyan79} showed in 1979 that linear programs (LPs) with rational coefficients can be solved in time polynomial in the encoding length of the input.
Megiddo~\cite{Megiddo83} asked whether LPs can also be solved in \emph{strongly polynomial time}, a question later included as the ninth problem on Smale's list~\cite{Smale98}.
Despite extensive research~\cite{Megiddo84,Tardos86,Orlin88,CohenMegiddo91,VavasisYe96,Vegh14,OlverVegh17,DadushHuibertsEtAl20,DadushNaturaVegh20,DadushEtAl24}, this question remained open for more than four decades.
Only recently, the first strongly polynomial algorithm for general LPs was given~\cite{OpenAI26LP}.

One of the oldest and most widely used algorithms for solving LPs is the simplex method, introduced by Dantzig~\cite{Dantzig1951Simplex}.
Its starting point is the observation that, if the feasible region is a nonempty polytope, an optimum is attained at a vertex~\cite[Theorem~2.7]{BertsimasTsitsiklis1997}.
Assuming that the objective function takes distinct values at the endpoints of every edge, orient each edge of the polytope towards the endpoint with the smaller objective value.
Since every nonoptimal vertex has an improving neighbor, the resulting orientation has a unique sink, namely the optimal vertex.
Similarly, every nonempty face also has a unique sink.
The simplex method follows a directed path from a given vertex to the sink, choosing an outgoing edge at each step according to a \emph{pivot rule}.
The good performance of the simplex method in practice has motivated extensive work on its average-case and smoothed complexity~\cite{Borgwardt1987,SpielmanTeng2004,DadushHuiberts2018,HLZ2023,BBHK2026}.
While many pivot rules are known to require exponentially many steps in the worst case~\cite{KleeMinty1972,Jeroslow1973,GoldfarbSit1979,DFH2023,DisserMosis2023,Black2025Pivots,DLMM2026}, it remained open for decades whether there exists a pivot rule under which only polynomially many vertices are visited in any LP.
The recent disproof of the \emph{polynomial Hirsch conjecture}~\cite{OpenAI2026Diameter} answered this question negatively, showing that even a shortest path from a given vertex to the optimum may have superpolynomial length.

An important special case is that of polytopes combinatorially equivalent to a hypercube.
In fact, in this case, there always exists a directed path from any vertex to the sink of length at most the dimension of the hypercube.
More generally, an orientation of the hypercube in which every face has a unique sink is called a \emph{unique sink orientation} (USO).
If the orientation contains no directed cycle, we call it an \emph{acyclic unique sink orientation} (AUSO).
We give the formal definitions and notation in Section~\ref{sec:preliminaries}.
In their seminal paper, Szab\'o and Welzl~\cite{SW} introduced the following query model.
In each step, an algorithm may query an arbitrary vertex of the hypercube and learns the directions of all edges incident to it.
Its goal is to find the sink using as few queries as possible.
The authors raised the following fundamental question.

\begin{question}[Szab\'o and Welzl~\cite{SW}]
Is there an algorithm that finds the sink of every $n$\nobreakdash-dimensional USO using a number of queries polynomial in $n$?
\end{question}

The connection to linear programming goes beyond the special case of LPs whose feasible region is a combinatorial cube.
In fact, G{\"a}rtner and Schurr~\cite{GS06} showed that solving an arbitrary LP reduces to finding the sink of a USO.
Thus, a positive answer to the question of Szab\'o and Welzl would yield a strongly polynomial algorithm for linear programming, provided that each query can be chosen in polynomial time.
Even after the resolution of Smale's problem, it remains natural to ask whether one can obtain a strongly polynomial algorithm for LPs by a combinatorial search for the sink that uses only the edge directions.

In this work, we answer the question of Szab\'o and Welzl negatively, 25 years after it was posed.
Our lower bound holds even if the orientation is acyclic and even for randomized algorithms.

\begin{theorem}\label{thm:main}
For every randomized algorithm for finding the sink of an AUSO, there is an {$n$-dimensional} AUSO on which the algorithm makes at least $n^{\Omega(\log n)} = \exp ( \Omega (\log^2 n) )$ queries in expectation.
\end{theorem}

The previous best lower bound for randomized algorithms was $n/2$, observed by Schurr and Szab\'o~\cite{SS}, who asked whether a superlinear lower bound was possible.
For deterministic algorithms, they proved a lower bound of $\Omega(n^2/\log n)$ queries, even on AUSOs.
On the day of the submission of this paper, Batziou, Fearnley, Hollender, and Savani~\cite{BFHS26} claimed to give a lower bound of $\Omega(n^3/\log n)$ for deterministic and $\Omega(n^2/\log n)$ for randomized algorithms.
Note that our lower bound of $\exp(\Omega(\log^2 n))=\Omega(n^{\Omega( \log n)})$ subsumes these results.

We remark that the USOs arising from the reduction of G{\"a}rtner and Schurr~\cite{GS06} belong to a special class known as \emph{realizable USOs}~\cite{FGKS14,GWW25}.
However, the hard instances we construct in our proof are not guaranteed to be realizable.
Our result therefore does not rule out a strongly polynomial combinatorial algorithm for LPs, but it does show that general USOs are too broad an abstraction of LPs for this purpose.

\paragraph{Further related work.}
The best known deterministic algorithm for finding the sink of a general USO is the improved Fibonacci Seesaw algorithm of Szab\'o and Welzl~\cite{SW}, which uses $O(1.61^n)$ queries.
Their randomized product algorithm yields an expected bound of $O(1.47^n)$ queries using an optimal strategy for the two-dimensional cube.
Combining their algorithm with an optimal strategy for the three-dimensional cube due to Rote (see~\cite{SW,Tes04}) yields the best known randomized upper bound of $O(1.44^n)$ expected queries.

For AUSOs, much better randomized upper bounds are known.
Gärtner~\cite{Gaertner02} showed that the \textsc{Random-Facet} algorithm of Kalai~\cite{Kalai1992Simplex} and Matou\v{s}ek, Sharir, and Welzl~\cite{MSW1996} finds the sink of an AUSO in at most $\exp(2\sqrt n)$ queries in expectation.
Recently, Hansen and Zwick~\cite{HZ26} improved this bound to $\exp(\sqrt{(2+o(1))n})$.
Closing the gap between this upper bound and our lower bound of~$\exp ( \Omega (\log^2 n))$ (Theorem~\ref{thm:main}) remains open.

Superpolynomial lower bounds on AUSOs were previously known for specific algorithms, including \textsc{Random-Facet}~\cite{Matousek94,Gaertner02} and \textsc{Random-Edge}~\cite{MS06,HZ16}.
The corresponding USOs are tailored to specific algorithms and can be easy for others.
For instance, \textsc{Random-Facet} can take $\exp(\Omega(\sqrt n))$ steps in expectation on Matou\v{s}ek-type USOs, yet G{\"a}rtner, Weber, and Widmer~\cite{GWW25} showed that $n$ queries suffice to find the sink of any such USO deterministically.

USOs were first studied by Stickney and Watson~\cite{StickneyWatson78} in the context of the linear complementarity problem for $P$-matrices.
Szab\'o and Welzl~\cite{SW} initiated the study of USOs as combinatorial objects in their own right.
Several restrictions on the matrix or on the orientation allow for polynomial-time algorithms~\cite{FoniokFGL2009,GT16,GWW25}.
G{\"a}rtner, Morris, and R{\"u}st~\cite{GMR08} extended the model from cubes to grids.
Borzechowski et al.~\cite{BFGSSW24} subsequently showed that finding the sink of a grid USO reduces in polynomial time to finding the sink of a cube USO.

\paragraph{Overview.}
We prove a stronger statement than Theorem~\ref{thm:main}, giving a trade-off between the number of queries an algorithm may make and the maximum outdegree of a vertex it is unlikely to find.
More precisely, we prove the following for any deterministic algorithm.\footnote{The main results (Theorems 2 and 3) and all numbered statements have been formally verified in Lean 4: \url{https://github.com/basicfeasible/USOsuperpolynomial-lean}.}

\begin{theorem}\label{thm:degree}
For every fixed $0\le\theta<1$ and all sufficiently large $n$, there is
a distribution $\mathcal D$ on acyclic USOs of dimension $n$ with the following property.
Run any deterministic algorithm on a USO drawn from $\mathcal D$.
The probability that it finds a vertex of outdegree at most $n^\theta$
within its first
\[
  \exp\!\left(\frac{1-\theta}{30} \cdot \log^2 n\right)
\]
queries is at most $\exp(-\log^2 n)$.
\end{theorem}

In Section~\ref{sec:family}, we introduce the family of USOs that we work with and establish some of its key properties.
More precisely, we work with USOs in which we additionally keep track of certain edges that we call \emph{certified}.
In our construction, we repeatedly modify USOs, and we use certification to guide which query answers we want to preserve.

To construct a hard distribution, we proceed iteratively.
We start with a very simple distribution of USOs for which finding a vertex of small outdegree in a single query is unlikely.
We then repeatedly turn a hard distribution into another hard distribution that allows the algorithm to make more queries, at the expense of decreasing the outdegree threshold.
Proving this iteration step is the central part of our paper.
In Section~\ref{sec:amplify}, we formally state what we achieve in a single iteration and show how this implies Theorem~\ref{thm:degree}.
In Section~\ref{sec:iterate}, we then turn to proving the iteration step.

For this, we construct a rooted tree in which each node is assigned a set of coordinates and a USO on these coordinates.
Starting at the leaves, we construct the USO at each non-leaf node by sampling a USO from the given distribution and replacing the orientations of certain faces using the USOs of its children.
The resulting USO is the one assigned to the root.
We then show that, to determine the answer to a query, it suffices to consider the random choices made along a single path starting at the root.
The key lemmas are that, if this path is short, the queried vertex has many outgoing edges, and that an algorithm is unlikely to query a vertex for which this path is long.
Together, these imply that finding a vertex with few outgoing edges within the allowed number of queries is unlikely.

Before turning to the construction, we show that Theorem~\ref{thm:degree} implies our main result, Theorem~\ref{thm:main}.

\begin{proof}[Proof of Theorem~\ref{thm:main} from Theorem~\ref{thm:degree}]
We apply Yao's principle~\cite{Yao77}. 
More precisely, fix $n\in\N$ sufficiently large, set $\theta=0$, and let $\mathcal D$ be the distribution given by Theorem~\ref{thm:degree}.
We prove the claim that any deterministic algorithm makes at least $q/2$ queries in expectation to find the sink of a USO drawn from $\mathcal D$, where $q:=\exp\!\left(\frac{1}{30}\cdot\log^2 n\right)$.
Since a randomized algorithm is a distribution over deterministic algorithms, the same lower bound holds for any randomized algorithm.
By averaging over the choice of USO, there is thus, for every randomized algorithm, a fixed acyclic USO on which it makes at least $q/2$ queries in expectation.
Since $q/2=\exp(\Omega(\log^2 n))$, it suffices to prove the claim.

For this, fix an arbitrary deterministic algorithm $\alg$.
Run $\alg$ on a USO drawn from~$\mathcal D$, and let~$N$ denote the number of queries it makes until it finds the sink.
Since the sink has outdegree~$0\le 1=n^\theta$, Theorem~\ref{thm:degree} gives
\[
  \Pr[N\le q]\le \exp(-\log^2 n).
\]
Therefore,
\[
  \mathbb E[N]
  \ge q\Pr[N>q]
  = q\bigl(1-\Pr[N\le q]\bigr)
  \ge q\bigl(1-\exp(-\log^2 n)\bigr)
  \ge \frac{q}{2},
\]
where the last inequality holds for all sufficiently large $n$.
This proves the claim and thus completes the proof of Theorem~\ref{thm:main}.
\end{proof}

\section{Preliminaries}
\label{sec:preliminaries}

We begin by introducing the notation and terminology used throughout the paper.

\paragraph{Cubes and faces.}
For a finite set $I$ of coordinates, we consider the cube with vertex set $\cube{I}$, in which two vertices are adjacent if they differ in exactly one coordinate.
We refer to this cube simply as $\cube{I}$ and call $|I|$ its dimension.
An \emph{$i$-edge} is an edge whose endpoints differ in coordinate~$i$, and we call $i$ the \emph{coordinate} of the edge.
The \emph{Hamming distance} between two vertices is the number of coordinates in which they differ.
For $J\subseteq I$ and $x\in\cube{I}$, we write $x|_J\in\cube{J}$ for the restriction of $x$ to the coordinates in $J$.

A \emph{face} of $\cube{I}$ is a set of vertices of the form
\[
  F(D,v)=\{x\in\cube{I} : x_i=v_i \text{ for every } i\in D\}
\]
for some $D\subseteq I$ and $v\in\cube{I}$.
A face is itself a cube with coordinate set $I\setminus D$, whose elements we call the \emph{free coordinates} of the face.
Note that $F(D,v)$ depends only on the coordinates of $v$ in~$D$, so that $F(D,w)=F(D,v)$ for every $w\in F(D,v)$.
We say that an edge is in a face $F$ if both of its endpoints are in $F$.

\paragraph*{Orientations.}
An orientation of $\cube{I}$ assigns a direction to each edge.
In such an orientation, we call the number of outgoing edges of a vertex its \emph{outdegree}.
A vertex of a face is called a \emph{sink} of that face if its outdegree within the face is zero.
If every face has exactly one sink, we call the orientation a \emph{unique sink orientation} (USO).
In particular, since the whole cube is itself a face, it has a unique sink, which we call the \emph{sink of the USO}.
If, in addition, the orientation contains no directed cycle, we call it an \emph{acyclic unique sink orientation} (AUSO).

Let $e=(x,y)$ be an $i$-edge directed from $x$ to $y$.
We say that $e$ \emph{points towards} a vertex $v$ if $y_i=v_i$.
It \emph{points towards} a face $F$ if $y$ has smaller Hamming distance to $F$ than $x$, and it \emph{points away from} $F$ if $y$ has larger Hamming distance to $F$ than $x$.
If $x\notin F$ and $y\in F$, we also say that $e$ \emph{points into} $F$.
For $F=F(D,v)$, the endpoints of $e$ have different Hamming distances to $F$ if and only if $i\in D$.
In this case, $e$ points towards $F$ if $y_i=v_i$ and away from $F$ otherwise.
In particular, an edge pointing towards $F$ points towards every vertex in $F$.
Conversely, an edge pointing towards a vertex in $F$ points towards $F$ if and only if its endpoints have different Hamming distances to $F$.

Throughout the paper, $\log$ denotes the natural logarithm and we write $\exp(x)$ for $e^x$.

\section{The family of certified USOs}
\label{sec:family}

In this section, we introduce the family of USOs used in our construction and establish some of its key properties.
We work with \emph{certified USOs}, in which we distinguish a subset of edges that we call \emph{certified}.
Certification serves solely as a tool in our analysis to specify which query answers we want to preserve when modifying a USO later in our construction.
In particular, the set of certified edges is hidden from the algorithm, and a query reveals only the directions of the edges incident to the queried vertex.

We will frequently use the following simple orientation, which has also appeared in previous works~\cite{SS,FoniokFGL2009}.
For a vertex $v\in\cube{I}$, the \emph{uniform USO towards $v$} is the orientation of~$\cube{I}$ in which every edge points towards $v$.
That is, an edge $\{x,y\}$ in coordinate $i$ points towards $x$ if and only if $x_i=v_i$.
Clearly, this is a USO, since the unique sink of each face is its vertex closest to $v$, and it is acyclic because every directed edge decreases the Hamming distance to~$v$.

\begin{definition}\label{def:family}
A \emph{certified USO} consists of an acyclic USO \(A\) and a subset of its edges, called \emph{certified edges}.
A face $F$ is \emph{certified} if every edge with exactly one endpoint in $F$ is certified and points into~$F$.
For a family $\mathcal S$ of certified USOs and a finite set $I$ of coordinates, we write $\mathcal S(I)$ for the set of members of $\mathcal S$ on $\cube{I}$.

The \emph{certified face-replacement family} $\mathcal R$ is the smallest family of certified USOs that contains all uniform USOs with every edge certified and is closed under the following \emph{face-replacement rule}:
Let~$F=F(E,u)$ be a certified face of $A\in\mathcal R(I)$ and let $B\in\mathcal R(I\setminus E)$.
We \emph{replace $F$ by $B$} as follows.
\begin{itemize}
    \item Every edge in $F$ receives the direction and certification status of the corresponding edge in $B$, identifying $F$ with $\cube{I\setminus E}$ by deleting the fixed coordinates.
    \item A certified edge with both endpoints outside $F$ that points away from $F$, i.e., whose traversal strictly increases the Hamming distance to $F$, loses its certification but keeps its direction.
    \item All other edges retain their direction and certification status.
\end{itemize}
\end{definition}

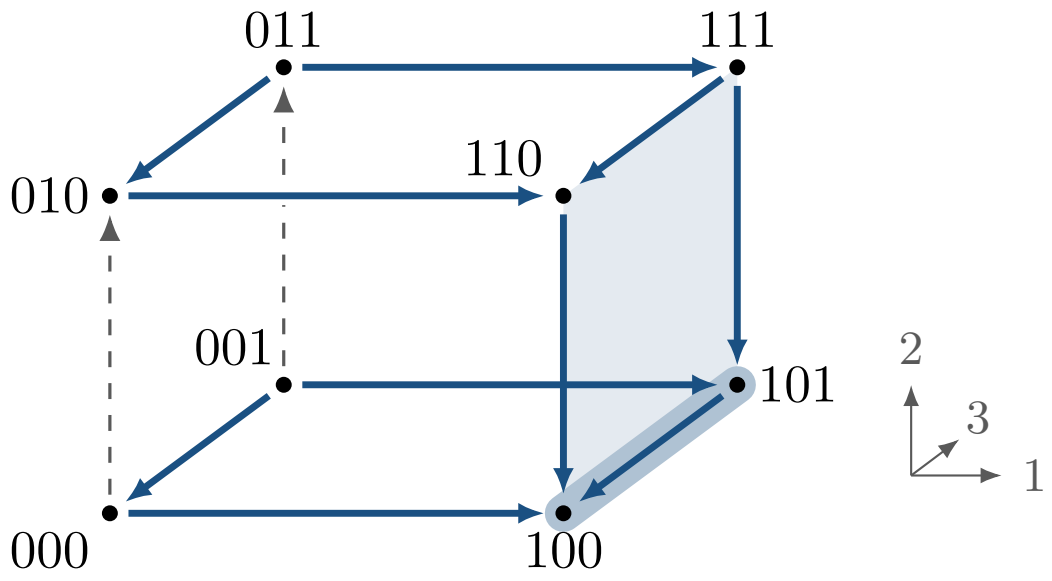
\begin{figure}
\centering
\begin{tikzpicture}[
  scale=1,font=\small,
  edge/.style={-{Latex[length=5pt,width=4pt]},shorten <=3.5pt,shorten >=3.5pt},
  certified/.style={edge,line width=1.3pt,certblue},
  uncertified/.style={edge,line width=.6pt,dashed,gray!70!black},
  front/.style={preaction={draw=white,line width=3.5pt,-,shorten <=6pt,shorten >=6pt}},
]
\definecolor{certblue}{RGB}{26,80,130}
\coordinate (000) at (0,0);
\coordinate (100) at (3,0);
\coordinate (010) at (0,2.1);
\coordinate (110) at (3,2.1);
\coordinate (001) at (1.15,.85);
\coordinate (101) at (4.15,.85);
\coordinate (011) at (1.15,2.95);
\coordinate (111) at (4.15,2.95);

\fill[certblue!12] (100)--(101)--(111)--(110)--cycle;
\draw[certblue!35,line width=7pt,line cap=round] (100)--(101);
\draw[certified] (001)--(101);
\draw[certified] (011)--(111);
\draw[certified] (011)--(010);
\draw[certified] (111)--(110);
\draw[certified] (111)--(101);
\draw[certified] (101)--(100);
\draw[uncertified] (001)--(011);
\draw[certified] (001)--(000);
\draw[certified,front] (010)--(110);
\draw[certified] (110)--(100);
\draw[certified] (000)--(100);
\draw[uncertified] (000)--(010);

\foreach \v in {000,100,010,110,001,101,011,111} \fill (\v) circle (1.5pt);
\node[below left] at (000) {\(000\)};
\node[below] at (100) {\(100\)};
\node[left] at (010) {\(010\)};
\node[above left] at (110) {\(110\)};
\node[above left,xshift=2pt] at (001) {\(001\)};
\node[right] at (101) {\(101\)};
\node[above] at (011) {\(011\)};
\node[above] at (111) {\(111\)};

\begin{scope}[shift={(5.3,.25)},gray!70!black,font=\footnotesize]
\draw[-{Latex[length=4pt]}] (0,0)--(.6,0) node[right] {\(1\)};
\draw[-{Latex[length=4pt]}] (0,0)--(0,.6) node[above] {\(2\)};
\draw[-{Latex[length=4pt]}] (0,0)--(.32,.24) node[above right,inner sep=1pt] {\(3\)};
\end{scope}
\end{tikzpicture}
\caption{Illustration of two successive face replacements.
Starting from the uniform USO towards~$110$, we first replace the shaded face $F(\{1\},100)$ by the uniform USO towards $100$.
We then replace the highlighted edge $F(\{1,2\},100)$ by itself.
This second replacement leaves all edge directions unchanged but causes the two dashed edges to lose their certification.
All thick edges remain certified.}
\label{fig:certification}
\end{figure}

Schurr and Szabó~\cite[Lemma~5]{SS} showed that replacing the orientation of a hypersink (i.e., a face $F$ where every edge with exactly one endpoint in $F$ points into $F$) in an AUSO by any AUSO on that face again yields an AUSO.
Since every certified face is a hypersink, $\mathcal R$ is thus a well-defined family of certified USOs.
Figure~\ref{fig:certification} illustrates a certified USO obtained from a uniform USO by two successive face replacements.

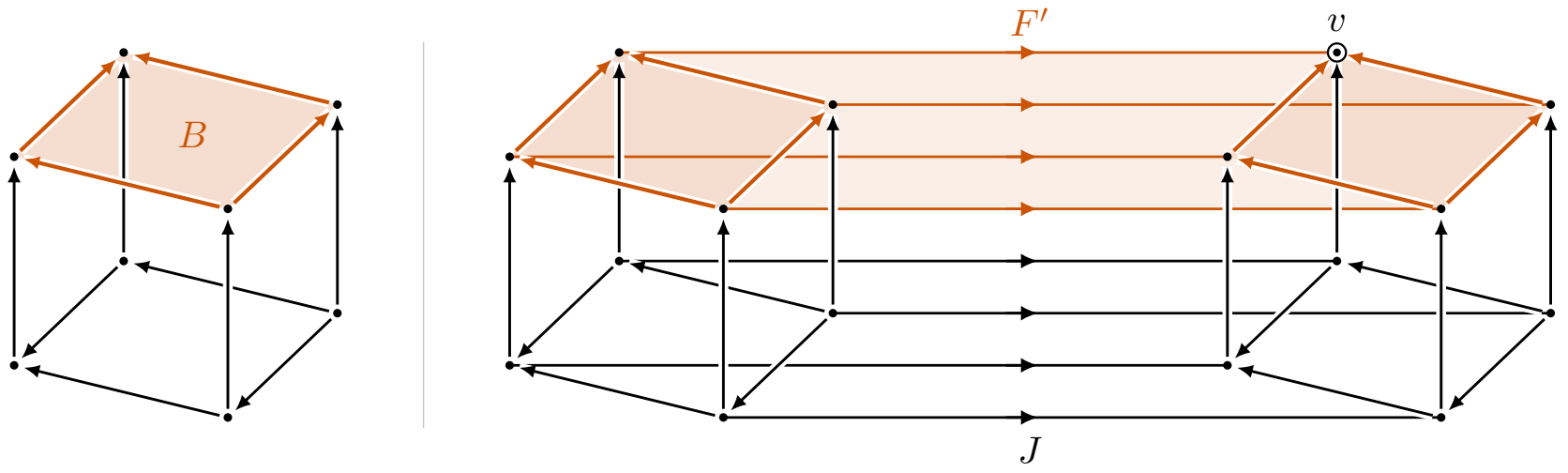
\begin{figure}
\centering
\scalebox{0.75}{%
\begin{tikzpicture}[
  font=\small,
  cubeEdge/.style={-{Latex[length=4.2pt,width=3.6pt]},line width=.73pt,shorten <=2.30pt,shorten >=2.65pt,preaction={draw=white,line width=2.65pt,-}},
  faceEdge/.style={cubeEdge,exAmber,line width=1.05pt},
  connector/.style={line width=.69pt}]
\definecolor{exAmber}{RGB}{203,83,4}
\def\exPoints{%
  \coordinate (000) at (0,0);
  \coordinate (001) at (-2.01,.49);
  \coordinate (100) at (0,1.96);
  \coordinate (101) at (-2.01,2.45);
  \coordinate (010) at (1.03,.98);
  \coordinate (011) at (-.98,1.47);
  \coordinate (110) at (1.03,2.94);
  \coordinate (111) at (-.98,3.43);}
\def\exShade{%
  \exPoints
  \fill[exAmber!19] (100)--(101)--(111)--(110)--cycle;}
\def\exCube{%
  \exPoints
  \foreach \a/\b in {000/001,010/011,010/000,011/001,000/100,001/101,010/110,011/111}
    \draw[cubeEdge] (\a)--(\b);
  \foreach \a/\b in {100/101,100/110,101/111,110/111}
    \draw[faceEdge] (\a)--(\b);
  \foreach \p in {000,001,010,011,100,101,110,111} \fill (\p) circle(1.14pt);}
\begin{scope}
  \exShade
  \exCube
  \node[exAmber] at (-.33,2.66) {$B$};
\end{scope}
\draw[black!22,line width=.35pt] (1.84,-.10)--(1.84,3.53);
\begin{scope}[xshift=4.66cm]
  \fill[exAmber!10] (0,1.96)--(6.75,1.96)--(7.78,2.94)--(5.77,3.43)--(-.98,3.43)--(-2.01,2.45)--cycle;
  \begin{scope}[xshift=6.75cm]
    \exShade
  \end{scope}
  \exShade
  \coordinate (midline) at (2.96,0);
  \foreach \p/\c in {000/black,001/black,010/black,011/black,100/exAmber,101/exAmber,110/exAmber,111/exAmber}{
    \draw[connector,\c] (\p)--++(6.75,0);
    \draw[connector,\c,-{Latex[length=4.6pt,width=4pt]}] (midline |- \p) ++(-.30,0)--++(.30,0);}
  \exCube
  \node[below=1.5pt] at (2.885,0) {$J$};
  \node[above,exAmber] at (2.885,3.45) {$F'$};
  \begin{scope}[xshift=6.75cm]
    \exCube
    \draw[fill=white,line width=.56pt] (111) circle(2.42pt);
    \fill (111) circle(1.05pt);
    \node[above=1.9pt] at (111) {$v$};
  \end{scope}
\end{scope}
\end{tikzpicture}%
}
\caption{
Illustration of the construction in Observation~\ref{obs:extend} for a coordinate set $J$ of size one.
The cube on the left is obtained by replacing a face $F$ by $B$.
On the right, the long edges in the new coordinate in $J$ join two copies of this cube and point towards $v$.
The orange edges form precisely the extension of $B$ by $J$ on the face $F'$.}
\label{fig:extension}
\end{figure}

The following observation shows that $\mathcal R$ is also closed under a simple extension to higher dimensions that we will use later on.
Roughly speaking, we extend a certified USO to a higher-dimensional cube by placing a copy of it in each face obtained by fixing all new coordinates and directing all edges between these copies towards a global vertex (cf.~Figure~\ref{fig:extension}).

\begin{observation}\label{obs:extend}
Let $A\in\mathcal R(I)$, let $J$ be a finite set of coordinates disjoint from $I$, and let $v\in\cube{I\cup J}$.
We define the \emph{extension of $A$ from $I$ to $I\cup J$ towards $v$} as follows.
Every edge $\{x,y\}$ in a coordinate of $I$ has the same orientation as the edge $\{x|_I,y|_I\}$ in $A$ and is certified if and only if the latter is certified.
Every edge in a coordinate of $J$ is certified and points towards $v$.

The result is a certified USO in $\mathcal R(I\cup J)$.
\end{observation}

\begin{proof}
Let $\mathcal R'$ be the family of all $A\in\mathcal R$ such that every extension of $A$ belongs to $\mathcal R$.
We show that $\mathcal R'$ contains all uniform USOs with every edge certified and is closed under the face-replacement rule, so that $\mathcal R'=\mathcal R$ by Definition~\ref{def:family}.

The first property follows immediately since extending a uniform USO with all edges certified again yields a uniform USO with all edges certified.
Next, consider a USO obtained by replacing a certified face $F$ of $A\in\mathcal R'(I)$ by $B\in\mathcal R'(I\setminus E)$, where $E$ is the set of coordinates fixed in $F$.
Consider an arbitrary extension of the resulting USO by a coordinate set $J$ towards a vertex $v$.

Observe that we obtain the same certified USO by first extending $A$ by $J$ towards $v$ and then performing the following face replacement, which is illustrated in Figure~\ref{fig:extension}.
In the extension of $A$, note that the face $ F':=\{x\in\cube{I\cup J}:x_i=u_i\text{ for all }i\in E\}$, where $u\in\cube{I}$ is some vertex such that $F=F(E,u)$, is certified, and we replace it by the extension of $B$ by $J$ towards $v$.
Since both extensions belong to $\mathcal R$, so does the resulting certified USO.
\end{proof}

Later in our construction, we will replace several faces containing a common vertex.
The following lemma shows how to certify all these faces simultaneously while preserving certain query answers.

We call a certified edge $\{x,y\}$ pointing towards $y$ a \emph{certified escape edge for a face $F$} if traversing it decreases the Hamming distance to $F$.
In this case, we say that $x$ \emph{has a certified escape edge for~$F$}.

\begin{lemma}\label{lem:place-faces}
Let $A\in\mathcal R(I)$ and let $F_1,\dots,F_s$ be faces of $\cube{I}$ containing a common vertex $v$.
Then there exists a certified USO $A'\in\mathcal R(I)$ with the following properties.
\begin{itemize}
    \item In $A'$, each face $F_j$ is certified and every vertex outside $F_j$ has a certified escape edge for $F_j$.
    \item If a vertex $x$ already has a certified escape edge for each of the faces $F_1,\dots,F_s$ in $A$, then $A$ and $A'$ give the same answer at $x$.
\end{itemize}
\end{lemma}

\begin{proof}
We prove the statement for a single face, i.e., for $s=1$, additionally requiring that every certified edge of $A$ pointing towards $v$ retains its direction and certification.
We first argue that this implies the desired statement by applying the construction successively to $F_1,\dots,F_s$.
Indeed, once $F_i$ is certified, every edge with exactly one endpoint in $F_i$ is certified and points into $F_i$, and thus towards $v$.
Consequently, all these edges retain their direction and certification, so $F_i$ remains certified.
Similarly, every certified escape edge for any of the faces points towards $v$ and thus retains its direction and certification throughout.
Hence, if a vertex $x$ initially has a certified escape edge for each face, the second property applies to $x$ at every step, so that the answer at $x$ remains unchanged.

We proceed similarly as in the proof of Observation~\ref{obs:extend}:
Let $\mathcal R'$ be the family of all $A\in\mathcal R$ for which the statement holds (in the case $s=1$ and additionally requiring that every certified edge pointing towards $v$ retains its direction and certification).
As in the proof of Observation~\ref{obs:extend}, we show that $\mathcal R'$ contains all uniform USOs with every edge certified and is closed under the face-replacement rule, so that $\mathcal R'=\mathcal R$ by Definition~\ref{def:family}.

First, let $A$ be uniform towards $u$ with every edge certified, and let $F=F(D,v)$.
Let $G$ be the smallest face containing both $F$ and $u$, i.e., $G=F(\{i\in D:u_i=v_i\},v)$.
Since $A$ is uniform towards $u\in G$, the face $G$ is certified.
To obtain $A'$, simply replace $G$ by the uniform USO towards~$v$ (restricted to the free coordinates) with every edge certified, using the face replacement rule in Definition~\ref{def:family}.
Then $A'$ is as required:
Since $u\in G$, no edge of $A$ points away from $G$, so all edges remain certified.
The orientation in $A'$ can be summarized as follows: every edge incident to a vertex in $G$ points towards $v$, while all other edges retain their direction, i.e., point towards $u$.
In particular, $F\subseteq G$ is certified and every edge previously pointing towards $v\in G$ still does so.
Moreover, every vertex in $G\setminus F$ has a certified escape edge for $F$ because it has an incident edge pointing to $v$, and every vertex outside of $G$ has a certified escape edge for $F$ because it has a certified escape edge for $G\supseteq F$.
Finally, a vertex has a certified escape edge for $F$ in $A$ if and only if it differs from $v$ in some coordinate $i\in D$ with $u_i=v_i$, i.e., if and only if it lies outside $G$.
All these vertices retain their answers and thus their certified escape edges for $F$.

It remains to show that $\mathcal R'$ is closed under the face-replacement rule.
For this, let $A$ be the USO obtained by replacing a certified face $R=F(I_R,v_R)$ of $B\in\mathcal R'(I)$ by $A_R\in\mathcal R'(I\setminus I_R)$.
To show that $A\in\mathcal R'$, let $F=F(I_F,v_F)$ be an arbitrary face of $A$.
Recall that we need to construct $A'\in\mathcal R(I)$ satisfying the two properties of the lemma for $F$ and additionally preserving the direction and certification of every certified edge of $A$ pointing towards $v_F$.

Since only the coordinates of $v_R$ in $I_R$ determine $R$, we may assume that $v_R\in R$ is chosen such that it agrees with $v_F$ outside $I_R$.
Then we have in particular that every certified edge of $A$ pointing towards $v_F$ also points towards $v_R$.
Indeed, if its coordinate $i$ is not in $I_R$, this follows from $(v_R)_i=(v_F)_i$ for such coordinates $i$.
If $i\in I_R$, this follows from the face-replacement rule, since every edge pointing away from $R$ lost its certification when replacing $R$.

We distinguish now two cases, where $F$ and $R$ intersect and where they are disjoint.
Suppose first that $F$ and $R$ intersect.
Then we have $v_R\in F\cap R$.
Since $B\in\mathcal R'$, we can obtain $B'$ with the desired properties for the face $F$ and the vertex $v_R$.
Since every edge with exactly one endpoint in $R$ is certified in $B$ and points towards $v_R$, the face $R$ remains certified in $B'$.
Similarly, since~$A_R\in\mathcal R'$, we can obtain $A_R'$ with the desired properties for the face $F\cap R$ and the vertex $v_F|_{I\setminus I_R}$.
Let $A'$ be the USO obtained by replacing $R$ in $B'$ by $A_R'$.

We now verify that $A'$ has the desired properties.
For any vertex in $R$, the certified escape edges for $F$ are precisely those for $F\cap R$, since all vertices in $R$ already agree with $v_F$ in the coordinates of $I_F\cap I_R$.
Since all edges entering $R$ remain certified and unchanged, the desired properties for vertices in $R$ thus follow from those of $A_R'$.

Outside $R$, neither face replacement changes any answer or removes the certification of an edge pointing towards $v_R$.
This includes all certified escape edges for $F$, since $v_R\in F$, as well as all certified edges of $A$ pointing towards $v_F$, as observed above.
Hence the desired properties follow from those of $B'$.

\emph{Suppose now that $F$ and $R$ are disjoint.}
Similarly to the uniform case, let $G$ be the smallest face containing both $F$ and $v_R$.
Every certified escape edge for $F$ in $A$ points towards both $v_F$ and~$v_R$ and thus lies in a coordinate of $I_F$ in which $v_F$ and $v_R$ agree.
Hence every such edge is also a certified escape edge for $G$.

Since $v_R\in G\cap R$, we can apply the preceding case to $G$ and $v_F$ and subsequently replace $G$ by the uniform USO towards $v_F$ with every edge certified.
By the same argument as in the uniform case, the resulting USO has all the desired properties.
\end{proof}

\section{Amplifying query bounds}\label{sec:amplify}

In the previous section, we introduced the family of certified USOs that we consider.
We now turn to constructing a distribution over this family under which finding a vertex of small outdegree requires many queries with high probability.

To this end, we define a \emph{\((q,p,t)\)-hard distribution of dimension \(d\)} to be a distribution on \(\mathcal R(\{1,\ldots,d\})\) such that every deterministic algorithm making at most \(q\) queries has probability at most \(p\) of querying a vertex with at most \(t\) certified outgoing edges.
Since every certified outgoing edge is an outgoing edge, to prove Theorem~\ref{thm:degree}, it suffices to construct, for every fixed $\theta\in[0,1)$ and all sufficiently large $n$, a
$(\exp(\frac{1-\theta}{30}\log^2 n),\exp(-\log^2 n),n^\theta)$-hard distribution of dimension $n$.

Our strategy is to start with a hard distribution allowing only a single query but a large number of certified outgoing edges.
We then iteratively increase the number of allowed queries at the expense of decreasing the threshold on the number of certified outgoing edges and increasing the allowed success probability.
The following proposition describes a single step of this iteration.
Proving it is the main challenge of this paper.

\begin{proposition}\label{lem:amplify}
Fix $n\in\N$ with $n \ge 3$ and $a\in(0,1]$ such that $1/a \in \N$.
Suppose there exist $q\in \N$ and $p\in [0,1]$ such that
\begin{equation}\label{eq:amplify-error}
qn\exp(- \lfloor n^{1/4} \rfloor /12)\le p,
\end{equation}
and, for every $d\in\{1,\ldots, n\}$, there is a $(q,p,ad-2\sqrt n)$-hard distribution of dimension $d$.
Then, for every $d\in\{1,\ldots, n\}$, there is an $(\lfloor n^{1/4} \rfloor q,n^2p,ad/8-2\sqrt n)$-hard distribution of dimension $d$.
\end{proposition}

Before proving this proposition, we first show how it implies Theorem~\ref{thm:degree} and thus Theorem~\ref{thm:main}.

\begin{proof}[Proof of Theorem~\ref{thm:degree} from Proposition~\ref{lem:amplify}]
The high-level idea is to start with a distribution that is hard when only one query is allowed and repeatedly apply Proposition~\ref{lem:amplify} to increase the number of allowed queries.
We claim that, for every integer $0\le j\le\log n$ and every dimension $d\le n$, there is a
\[
  \left(m^j,\,n^{2j}p_0,\,\frac{d}{4\cdot 8^j}-2\sqrt n\right)
  \text{-hard distribution},
\]
where $m:=\lfloor n^{1/4}\rfloor$ and $p_0:=n\exp(-m/12)$. Note that, for $j\leq\log n$ and sufficiently large $n$, we have $n^{2j}p_0<1$, as required to apply Proposition~\ref{lem:amplify}.
We prove this claim by induction on $j$.

For the base case ($j=0$, when only one query is allowed), fix a dimension $d\le n$ and let $\mathcal D$ be the distribution obtained by choosing a vertex $v$ of the $d$-dimensional hypercube uniformly at random and taking the uniform orientation towards $v$ with every edge certified.
Recall that the resulting certified USOs belong to the family $\mathcal R$.
Fix a deterministic algorithm and let $x$ be its first query.
Since $x$ is independent of $v$, the events $x_i\ne v_i$ ($i\in \{1,\dots, d\}$) are independent and each has probability $1/2$.
The edge in coordinate $i$ is outgoing at $x$ precisely when $x_i\ne v_i$, so the number $X$ of certified outgoing edges at $x$ is binomially distributed with $d$ trials and success probability $1/2$, so that $\mathbb{E}[X]=d/2$.
Since $\mathbb E[X]=d/2$, the multiplicative Chernoff bound gives $\Pr[X\le d/4]=\Pr[X\le \mathbb E[X]/2]\le \exp(-d/16)$.
If $d\ge 8\sqrt n$, this gives $\Pr[X\le d/4-2\sqrt n]\le \exp(-d/16)\le p_0$.
Otherwise, the threshold $d/4-2\sqrt n$ is negative, so the claim holds trivially.

Now suppose the claim holds for $j$ and that $j+1\le\log n$.
Setting $q:=m^j$, $p:=n^{2j}p_0$, and $a:=1/(4\cdot 8^j)$, we note that condition \eqref{eq:amplify-error} in Proposition~\ref{lem:amplify} is fulfilled since
\[
qn\exp(-m/12)=m^jp_0\leq n^{2j}p_0=p,
\]
where the last inequality holds for $n$ large enough.
Therefore, we can apply Proposition~\ref{lem:amplify}, which immediately proves the claim for $j+1$ and therefore completes the induction.

Taking $d=n$ and $j=\lceil(1-\theta)\log n/6\rceil$ in the claim gives the required query budget, since $m\geq n^{1/5}$ for sufficiently large $n$.
Since $\log 8<3$, we have $8^j=o(n^{(1-\theta)/2})$, so the degree threshold exceeds $n^\theta$ for all sufficiently large $n$.
Moreover, since $j\leq\log n$, we have $n^{2j}p_0=\exp((2j+1)\log n-m/12)\leq\exp(-\log^2 n)$ for sufficiently large $n$.
\end{proof}

\section{The recursive construction: proof of Proposition~\ref{lem:amplify}}
\label{sec:iterate}

In the previous section, we showed that Proposition~\ref{lem:amplify} implies our main results.
We now turn to its proof.

Throughout this section, fix $n,a,q,p$ as in the assumptions of Proposition~\ref{lem:amplify}.
In particular, we assume \eqref{eq:amplify-error}.
For each coordinate set $I\subseteq\{1,\dots,n\}$, let $\mathcal D_I$ be a $(q,p,a|I|-2\sqrt n)$-hard distribution on $\mathcal R(I)$, whose existence is guaranteed by the assumptions of the proposition.
We simply write $\mathcal D$ whenever $I$ is clear from context.
Moreover, we write $m:=\lfloor n^{1/4}\rfloor$.

In the next subsection, we construct the new distributions and in the subsequent subsections prove that they have the required hardness.

\subsection{The USO construction}

Fix the dimension $d$ for which we construct the new distribution.
The construction proceeds in two stages.

First, we construct a rooted tree, called the \emph{coordinate tree}, and assign each node a set of coordinates.
We refer to the vertices of the tree as \emph{nodes} to distinguish them from cube vertices.
The structure of the tree is deterministic, whereas the coordinate sets are assigned randomly, proceeding top down.
In particular, the coordinate set of each node is determined by the random choices made at its ancestors.
In the second stage, we equip each node with a certified USO, proceeding bottom up.
The random choices made at distinct nodes in this stage are independent.
In the analysis, we will sometimes fix the random choices of both stages up to a certain depth and argue about the remaining randomness at greater depths.

The tree is defined as follows.

\begin{definition}\label{def:coordinate-tree}
The \emph{coordinate tree} is a rooted tree in which every node $u$ carries a \emph{coordinate set}~$I^u\subseteq\{1,\dots,d\}$.
The tree and its coordinate sets are recursively constructed as follows.

We first create the root $r$ with coordinate set $I^r:=\{1,\dots,d\}$.
Starting at the root, we proceed as follows at each node $u$.
If $u$ has depth $m$ or $|I^u|<8\sqrt n/a$, we declare $u$ a leaf.
Otherwise, we give $u$ exactly $k:=\lfloor a|I^u|/(8m)\rfloor$ children $u_1,\dots,u_k$.
We choose the \emph{blocks} $(D_1^u,\dots,D_k^u)$ of $u$ uniformly at random among all $k$-tuples of pairwise disjoint subsets of $I^u$, each of size $8m/a$.
For each $j\in\{1,\dots,k\}$, we set
\(
    I^{u_j}:=I^u\setminus(D_1^u\cup\cdots\cup D_j^u).
\)
We then apply the same procedure recursively to each child $u_j$.
\end{definition}

Observe that the shape of the coordinate tree and the sizes of its coordinate sets do not depend on the random choices.
The tree has depth at most $m$, and the nodes at depth $m$ will play a special role in our proof.
Whenever the node $u$ is clear from context, we omit the superscript $u$ and simply write $I$ and $D_1,\dots,D_k$.

Next, we assign a certified USO to every node of the coordinate tree.
To this end, we run $\construct(r)$ at the root $r$, which is formally defined in Algorithm~\ref{alg:fill-internal-node}.
Roughly speaking, at each node $u$ with coordinate set $I$, the algorithm first chooses a vertex $v\in\cube{I}$ uniformly at random.
If $u$ is a leaf, it returns the uniform USO towards $v$.
Otherwise, it samples a certified USO from~$\mathcal D$ and defines a family of faces for each block $D_j$ using $v$.
It then applies Lemma~\ref{lem:place-faces} to certify all these faces simultaneously, allowing it to subsequently replace them using the USOs assigned to the respective children.

\begin{figure}
\centering
\begin{tikzpicture}[x=1cm,y=1cm,font=\footnotesize,
  e/.style={-{Latex[length=3.4pt,width=3pt]},line width=.55pt,shorten <=1.9pt,shorten >=1.9pt},
  g/.style={-{Latex[length=3.4pt,width=3pt]},line width=.55pt},
  twohead/.style={-{Latex[length=3.4pt,width=3pt,color=csecond]}},
  axis/.style={-{Latex[length=3pt,width=2.6pt]},line width=.45pt}]
\definecolor{cfirst}{RGB}{0,90,181}
\definecolor{csecond}{RGB}{230,120,0}
\def\pts{%
  \coordinate (000) at (0,0);       \coordinate (100) at (1.2,.2);
  \coordinate (010) at (-.25,1.1);  \coordinate (110) at (.95,1.3);
  \coordinate (001) at (.55,.45);   \coordinate (101) at (1.75,.65);
  \coordinate (011) at (.3,1.55);   \coordinate (111) at (1.5,1.75);}
\def\dots{\foreach \p in {000,100,010,110,001,101,011,111} \fill (\p) circle (.9pt);}
\def\twice#1#2{\draw[e,cfirst,twohead] (#1)--(#2);}
\def\mixedcube{\pts
  \fill[csecond!20] (000)--(100)--(101)--(001)--cycle;
  \fill[cfirst!14] (000)--(001)--(011)--(010)--cycle;
  \foreach \s/\t in {110/010,111/011,110/100,111/101,110/111} \draw[e] (\s)--(\t);
  \foreach \s/\t in {010/000,011/001,011/010} \draw[e,cfirst] (\s)--(\t);
  \foreach \s/\t in {100/000,101/001,101/100} \draw[e,csecond] (\s)--(\t);
  \twice{001}{000}
  \dots}
\def\plaincube{\pts
  \foreach \s/\t in {110/010,111/011,110/100,111/101,110/111,010/000,011/001,011/010,100/000,101/001,101/100,001/000} \draw[e] (\s)--(\t);
  \dots}
\def\copycube#1{\pts
  \foreach \s/\t in {000/100,010/110,001/101,011/111,000/010,100/110,001/011,101/111,000/001,100/101,010/011,110/111} \draw[e,#1] (\s)--(\t);
  \dots}
\def\twicecube{\pts
  \foreach \s/\t in {000/100,010/110,001/101,011/111,000/010,100/110,001/011,101/111,000/001,100/101,010/011,110/111} {\twice{\s}{\t}}
  \dots}
\def\mixedrow#1{%
  \foreach \o/\c in {.2/csecond,.65/csecond,1.1/cfirst,1.55/cfirst,1.3/black,1.75/black} \draw[g,color=\c] (2.8,#1+\o)--(2.1,#1+\o);
  \foreach \o in {0,.45} \draw[g,cfirst,twohead] (2.8,#1+\o)--(2.1,#1+\o);}
\def\mixedcolumn#1{%
  \foreach \o/\c in {-.25/cfirst,.3/cfirst,1.2/csecond,1.75/csecond,.95/black,1.5/black} \draw[g,color=\c] (#1+\o,2.55)--(#1+\o,1.85);
  \foreach \o in {0,.55} \draw[g,cfirst,twohead] (#1+\o,2.55)--(#1+\o,1.85);}
\def\row#1#2{\foreach \o in {0,.2,.45,.65,1.1,1.3,1.55,1.75} \draw[g,#2] (2.8,#1+\o)--(2.1,#1+\o);}
\def\column#1#2{\foreach \o in {-.25,0,.3,.55,.95,1.2,1.5,1.75} \draw[g,#2] (#1+\o,2.55)--(#1+\o,1.85);}
\def\target{\draw (.25,0) circle (2.3pt); \node[below left,inner sep=2pt] at (.25,0) {\(v\)};}
\begin{scope}[shift={(0,1.1)}]
\node[above] at (1.05,3.05) {coordinate sets};
\foreach \i in {1,3} \draw[fill=cfirst!14] (.42*\i-.42,2.2) rectangle (.42*\i,2.58) node[midway] {\(\i\)};
\foreach \i in {2,4} \draw[fill=csecond!20] (.42*\i-.42,2.2) rectangle (.42*\i,2.58) node[midway] {\(\i\)};
\draw (1.68,2.2) rectangle (2.1,2.58) node[midway] {\(5\)};
\draw[decorate,decoration={brace,amplitude=2.5pt}] (.03,2.64)--(.81,2.64) node[midway,above=2pt] {\(D_1\)};
\draw[decorate,decoration={brace,amplitude=2.5pt}] (.87,2.64)--(1.65,2.64) node[midway,above=2pt] {\(D_2\)};
\foreach \i in {3,4,5} \draw (.42*\i-.42,1.3) rectangle (.42*\i,1.68) node[midway] {\(\i\)};
\draw (1.68,.4) rectangle (2.1,.78) node[midway] {\(5\)};
\node[left] at (0,2.39) {\(u\)};
\node[left] at (.84,1.49) {\(u_1\)};
\node[left] at (1.68,.59) {\(u_2\)};
\draw[densely dotted] (.84,2.2)--(.84,1.68) (1.68,2.2)--(1.68,1.68) (1.68,1.3)--(1.68,.78) (2.1,2.2)--(2.1,1.68) (2.1,1.3)--(2.1,.78);
\draw[->,>={Latex[length=4pt,width=3.5pt]}] (2.22,1.49)--(2.62,1.49);
\draw[->,>={Latex[length=4pt,width=3.5pt]}] (2.22,.59)--(2.62,.59);
\begin{scope}[shift={(2.95,.97)},scale=.6]
\pts
\foreach \s/\t in {000/100,010/110,001/101,011/111,000/010,100/110,001/011,101/111,000/001,100/101,010/011,110/111} \draw[e,line width=.45pt,shorten <=1.3pt,shorten >=1.3pt,-{Latex[length=2.6pt,width=2.3pt]}] (\s)--(\t);
\foreach \p in {000,100,010,110,001,101,011,111} \fill (\p) circle (.6pt);
\end{scope}
\node[right] at (4.0,1.49) {\(B_{u_1}\)};
\draw[e,shorten <=1.3pt,shorten >=1.3pt] (3.13,.73)--(2.8,.46);
\fill (3.13,.73) circle (.7pt) (2.8,.46) circle (.7pt);
\node[right] at (3.18,.59) {\(B_{u_2}\)};
\end{scope}
\begin{scope}[shift={(.1,.15)}]
\draw[axis] (0,0)--(.55,0) node[right,inner sep=1pt] {\(1\)};
\draw[axis] (0,0)--(0,.55) node[above,inner sep=1pt] {\(2\)};
\end{scope}
\begin{scope}[shift={(1.75,.15)}]
\draw[axis] (0,0)--(.6,.1) node[right,inner sep=1pt] {\(3\)};
\draw[axis] (0,0)--(-.125,.55) node[above,inner sep=1pt] {\(4\)};
\draw[axis] (0,0)--(.33,.27) node[above right,inner sep=.5pt] {\(5\)};
\end{scope}
\begin{scope}[shift={(5.2,0)}]
\foreach \x/\y in {.25/0,3.15/0,.25/2.65,3.15/2.65} {\begin{scope}[shift={(\x,\y)}]\mixedcube\end{scope}}
\target
\mixedrow{0}\mixedrow{2.65}\mixedcolumn{.25}\mixedcolumn{3.15}
\node[above] at (2.45,5.0) {lines~\ref{line:fill-loop}--\ref{line:fill-replace} for \(j=2\)};
\end{scope}
\begin{scope}[shift={(11.05,0)}]
\fill[cfirst!14,rounded corners=4pt] (-.42,-.8) rectangle (2.05,4.95);
\fill[csecond!20,rounded corners=4pt,fill opacity=.55] (-.42,-.8) rectangle (5.0,1.8);
\draw[cfirst!60,rounded corners=4pt] (-.42,-.8) rectangle (2.05,4.95);
\draw[csecond!70,rounded corners=4pt] (-.42,-.8) rectangle (5.0,1.8);
\node[anchor=north west,inner sep=3pt] at (-.42,4.95) {\(F(\{1\},v)\)};
\node[anchor=south east,inner sep=3pt] at (5.0,-.8) {\(F(\{2\},v)\)};
\begin{scope}[shift={(.25,0)}]\twicecube\end{scope}
\begin{scope}[shift={(.25,2.65)}]\copycube{cfirst}\end{scope}
\begin{scope}[shift={(3.15,0)}]\copycube{csecond}\end{scope}
\begin{scope}[shift={(3.15,2.65)}]\plaincube\end{scope}
\target
\row{0}{csecond}\row{2.65}{black}\column{.25}{cfirst}\column{3.15}{black}
\node[above] at (2.45,5.0) {lines~\ref{line:fill-loop}--\ref{line:fill-replace} for \(j=1\)};
\end{scope}
\end{tikzpicture}
\caption{Illustration of the face replacements in $\construct(u)$ for $m=2$, $D_1=\{1,2\}$ and $D_2=\{3,4\}$.
On the left, we show the coordinate sets of $u$ and its children and the USOs assigned to the children.
Starting from the uniform USO towards $v$, we first replace the faces $F(\{3\},v)$ and~$F(\{4\},v)$ by extensions of $B_{u_2}$ (middle).
We then replace the faces $F(\{1\},v)$ and $F(\{2\},v)$ by extensions of $B_{u_1}$, obtaining $B_u$ (right).
In each step, the two faces being replaced are highlighted in blue and orange, with edges belonging to both faces drawn in blue with orange arrowheads.}
\label{fig:construct-pair}
\end{figure}
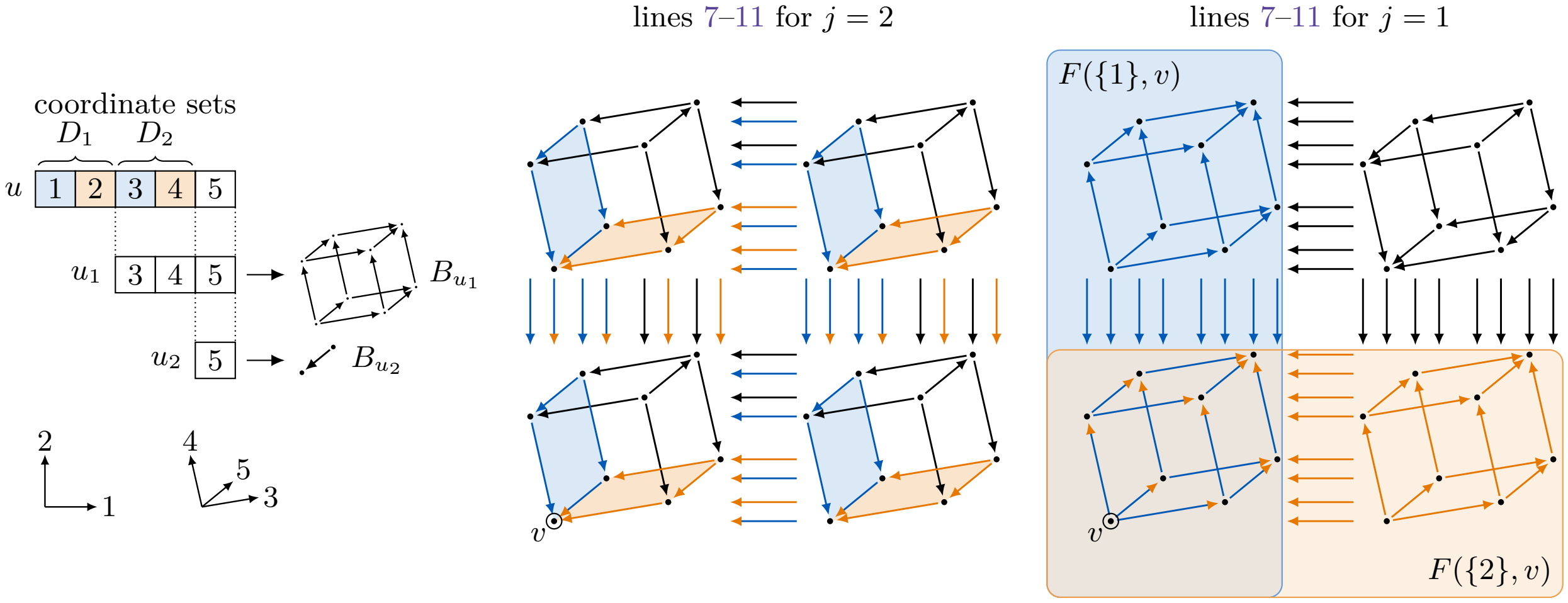

The result of the construction is the certified USO assigned to the root $r$.
For every node $u$, we write $B_u$ for the certified USO assigned to $u$, that is, the one returned by the call $\construct(u)$.
In particular, the result of the construction is $B_r$.
Figure~\ref{fig:construct-pair} illustrates a call to $\construct(u)$ in a small example.
We next observe that the procedure is well defined.

\begin{algorithm}
\caption{$\construct(u)$}
\label{alg:fill-internal-node}
\setcounter{coderow}{0}
\renewcommand*{\theHcoderow}{fill.\arabic{coderow}}
\iorow{Input:}{node \(u\) of the coordinate tree with coordinate set \(I:=I^u\) and $k$ children \(u_1,\ldots,u_k\)}
\iorow{Output:}{a certified USO in \(\mathcal R(I)\)}
\vspace{2pt}\hrule\vspace{3pt}
\row[line:fill-target]{0}{choose \(v\) uniformly from \(\cube{I}\)}{}
\row{0}{\kw{if} \(u\) is a leaf \kw{then}}{}
\row[line:fill-leaf]{1}{\kw{return} the uniform USO towards \(v\), with every edge certified}{\reference{Definition~\ref{def:family}}}
\row[line:fill-sample]{0}{sample \(A\) from $\mathcal{D}_I$}{\reference{the distribution guaranteed by assumption of Proposition~\ref{lem:amplify}}}
\row{0}{\(\mathcal F_j \gets \{F(K,v):K\subseteq D_j,\ |D_j\setminus K|=m-1\}\) for each $j\in \{1,\dots, k\}$}{}
\row[line:fill-place]{0}{apply Lemma~\ref{lem:place-faces} to \(A\) and the faces in \(\bigcup_j\mathcal F_j\), which all contain \(v\), to obtain \(A'\)}{}
\row[line:fill-loop]{0}{\kw{for} \(j=k,k-1,\ldots,1\) \kw{do}}{}
\row[line:fill-child]{1}{\(B_{u_j}\gets\construct(u_j)\)}{}
\row{1}{\kw{for each} face \(F(K,v)\in\mathcal F_j\) \kw{do}}{}
\row[line:fill-extend]{2}{\(\bar B_{u_j}\gets\) extension of $B_{u_j}$ from \(I\setminus(D_1\cup\cdots\cup D_j)\) to \(I\setminus K\) towards \(v|_{I\setminus K}\)}{\reference{Observation~\ref{obs:extend}}}
\row[line:fill-replace]{2}{replace \(F(K,v)\) in \(A'\) by \(\bar B_{u_j}\) using the face-replacement rule}{\reference{Definition~\ref{def:family}}}
\row[line:fill-assign]{0}{\kw{return} \(A'\)}{}
\end{algorithm}

\begin{observation}\label{obs:well-defined}
For every node $u$, the call $\construct(u)$ is well defined and returns a certified USO in $\mathcal R(I^u)$.
\end{observation}

\begin{proof}
It suffices to show that, for a non-leaf node $u$, every face is certified when it is replaced on line~\ref{line:fill-replace}.
By Lemma~\ref{lem:place-faces}, all faces in $\bigcup_j\mathcal F_j$ are certified after line~\ref{line:fill-place}.
It remains to argue that replacing a face $F=F(K,v)\in\mathcal F_j$ preserves the certification of every face $G=F(K',v)\in\mathcal F_\ell$ still to be replaced.
Since the blocks are considered in reverse order, we have $\ell\leq j$.

Consider an edge $e$ with exactly one endpoint in $G$.
Replacing $F$ can affect $e$ only if both of its endpoints lie in $F$, so assume this is the case.
Then the coordinate of $e$ belongs to $K'\subseteq D_\ell$ but does not belong to $K$.
Hence it belongs to $I\setminus K$ but not to $I\setminus (D_1 \cup \dots \cup D_j)$, since $\ell\leq j$.
Thus, when face $F$ is considered, the coordinate of $e$ is added when extending $B_{u_j}$ from $I\setminus (D_1 \cup \dots \cup D_j)$ to $I\setminus K$.
By the definition of extension, $e$ is therefore certified and points towards $v$, and hence towards $G=F(K',v)$.
This proves that $G$ remains certified.
\end{proof}

\subsection{The answer to a vertex query}

In this subsection, we show that the answer to a query in $B_r$ depends only on the random choices made along a single path in the coordinate tree.

To describe this path, consider a non-leaf node $u$ with coordinate set $I$ and blocks $D_1,\dots,D_k$.
We say that a vertex $x\in\cube{I}$ is \emph{close} to the block $D_j$ if it is contained in one of the faces in $\mathcal F_j$ (defined in line~5 of Algorithm~\ref{alg:fill-internal-node}).
This is the case if and only if
\[
    \bigl|\{i\in D_j:x_i\ne v_i\}\bigr|<m,
\]
where $v$ denotes the vertex chosen in $\construct(u)$.

Suppose that $D_j$ is the first block to which $x$ is close.
Since the blocks are processed in reverse order, the last face containing $x$ to be replaced belongs to $\mathcal F_j$.
As this face is replaced by an extension of the USO assigned to $u_j$, the only child we need to consider to determine the answer at $x$ is $u_j$.
We make this precise in Lemma~\ref{lem:node-pair}.
The following definition describes the resulting path in the coordinate tree, which we call the \emph{route} of the queried vertex.

\begin{definition}\label{def:route-tree}
The \emph{route} of a vertex $x\in\cube{\{1,\dots,d\}}$ is the path in the coordinate tree that starts at the root and is recursively determined by the following rule.
At a node $u$, the route ends if $u$ is a leaf or if $x|_{I^u}$ is close to none of its blocks.
Otherwise, the route continues to the child $u_j$, where $j$ is the smallest index such that $x|_{I^u}$ is close to $D_j^u$.
The \emph{length} of a route is the number of its edges, so it equals the depth of its last node, where the root has depth~$0$.
\end{definition}

We next show that the answer to a query at $x$ depends only on the random choices made along the route of $x$.
We also derive some lower bounds on the number of certified outgoing edges that we will use later.
For a certified USO $U$ and a vertex $x$, let $\cert_U(x)$ denote the number of certified outgoing edges at $x$ in $U$.
We omit the subscript $U$ when it is clear from context.

\begin{lemma}\label{lem:node-pair}
Let $u$ be a non-leaf node of the coordinate tree with $k$ children, and consider the call $\construct(u)$.
In this call, let $v$ be the vertex chosen on line~\ref{line:fill-target}, and let $A'$ be the certified USO obtained on line~\ref{line:fill-place}, before any replacements.
For every $x\in\cube{I^u}$, the following holds.
\begin{enumerate}
    \item If $x$ is close to no block of $u$, then $B_u$ and $A'$ give the same answer at $x$, and $\cert_{B_u}(x)\ge km$.
    \item Otherwise, let $j$ be the smallest index such that $x$ is close to block $D_j^u$.
    In $B_u$, all edges at $x$ in coordinates $D_1^u\cup\cdots\cup D_j^u$ point towards $v$.
    In the remaining coordinates, the answer at $x$ coincides with that at $x|_{I^{u_j}}$ in $B_{u_j}$.
    Moreover,
    \[
        \cert_{B_u}(x)\ge (j-1)m+\cert_{B_{u_j}}(x|_{I^{u_j}}).
    \]
\end{enumerate}
In particular, the answer at a vertex $x$ in $B_r$ can be computed using only the blocks $D_i^u$, the vertices~$v$ chosen in $\construct(u)$, and the answers at $x|_{I^u}$ in $B_u$ for nodes $u$ on the route of~$x$.
Consequently, it depends only on the random choices along the route of $x$.
\end{lemma}

\begin{proof}
Throughout the proof, we consider the call $\construct(u)$ from the statement, and all line numbers refer to this call.
We omit the superscript $u$ and write $I$ and $D_1,\dots,D_k$ for the coordinate set and the blocks of $u$, and for every $j\in\{1,\dots,k\}$, we write $D_{\le j}:=D_1\cup\dots\cup D_j$, so that $I^{u_j}=I\setminus D_{\le j}$ (Definition~\ref{def:coordinate-tree}).
Moreover, we fix a vertex $x\in\cube{I}$.

Recall from Section~\ref{sec:preliminaries} that, for every $K\subseteq I$, traversing an $i$-edge $e$ changes the Hamming distance to $F(K,v)$ only if $i\in K$, and that, in this case, it decreases the distance if $e$ points towards~$v$ and increases it otherwise.

Both statements of the lemma compare the edges at $x$ in $B_u$ with those in $A'$ or in $B_{u_j}$ for some $j\in\{1,\dots,k\}$.
The algorithm turns $A'$ into $B_u$ by the face replacements on line~\ref{line:fill-replace}.
We therefore first describe how a single one of these face replacements affects the direction and the certification status of an edge.
Consider an execution of line~\ref{line:fill-replace}, which replaces a face $F=F(K,v)\in\mathcal F_j$ by the extension $\bar B_{u_j}$ of $B_{u_j}$, and let $e$ be an $i$-edge, for some $j\in\{1,\dots,k\}$, $K\subseteq I$ and $i\in I$.
Since $F$ is certified when it is replaced (Observation~\ref{obs:well-defined}), the replacement follows the face-replacement rule (Definition~\ref{def:family}).
We will use the following three observations, which hold for every such replacement and every such edge:
\begin{itemize}
    \item[(a)] If $e$ is not an edge in $F$, then $e$ retains its direction (by Definition~\ref{def:family}).
    If, moreover, $e$ is certified and either $e$ points towards $v$ or $i\notin K$, then $e$ remains certified (by Definition~\ref{def:family}, since traversing $e$ does not increase the Hamming distance to $F$, so $e$ does not point away from $F$).
    \item[(b)] If $e$ is an edge in $F$ and $i\in D_{\le j}$, then, after the replacement, the edge $e$ is certified and points towards $v$ (the edge $e$ receives the direction and certification status of the corresponding edge in $\bar B_{u_j}$, and $i$ is one of the coordinates added when extending $B_{u_j}$ from $I\setminus D_{\le j}$ to $I\setminus K$ towards $v|_{I\setminus K}$ on line~\ref{line:fill-extend} (Observation~\ref{obs:extend})).
    \item[(c)] If $e$ is an edge in $F$ and $i\notin D_{\le j}$, then, after the replacement, the edge $e$ has the direction and certification status of the corresponding edge in $B_{u_j}$, which is obtained by restricting both endpoints of $e$ to $I^{u_j}$ (the edge $e$ receives the direction and certification status of the corresponding edge in $\bar B_{u_j}$, which coincide with those of the corresponding edge in $B_{u_j}$ by the definition of the extension (Observation~\ref{obs:extend})).
\end{itemize}

We now prove the first statement of the lemma.
Suppose that $x$ is close to no block of $u$, that is, the vertex $x$ lies in none of the faces in $\mathcal F_1\cup\dots\cup\mathcal F_k$, which are precisely the faces replaced on line~\ref{line:fill-replace}.
Hence no edge at $x$ is an edge in a replaced face, and, by observation~(a), every edge at $x$ retains its direction in every replacement.
Therefore, $B_u$ and $A'$ give the same answer at $x$.

It remains to show that $\cert_{B_u}(x)\ge km$.
For $j\in\{1,\ldots,k\}$, let $S_j$ be the set of coordinates $i\in D_j$ in which $x$ has a certified outgoing edge pointing towards $v$ in $A'$.
For every $i\in S_j$, the $i$-edge at $x$ is outgoing at $x$, and, by observation~(a), it retains its direction and remains certified in every replacement.
Hence it is a certified outgoing edge at $x$ in $B_u$.
Since the blocks are pairwise disjoint, it thus suffices to show that $|S_j|\ge m$ for every $j$.

Suppose, for a contradiction, that $|S_j|\le m-1$ for some $j$.
Since $a\in(0,1]$, the block $D_j$ has $8m/a\ge 8m>m-1$ elements, so there is a set $K\subseteq D_j\setminus S_j$ with $|D_j\setminus K|=m-1$.
Then $F(K,v)\in\mathcal F_j$, so $x\notin F(K,v)$.
Thus, by the first property in Lemma~\ref{lem:place-faces}, which we applied on line~\ref{line:fill-place}, the vertex $x$ has a certified escape edge for $F(K,v)$ in $A'$.
This is a certified $i$-edge~$e$ that is outgoing at $x$ and whose traversal decreases the Hamming distance to $F(K,v)$, which means that $i\in K$ and~$e$ is outgoing at $x$ and points towards $v$.
Thus $i\in S_j\cap K$, contradicting the choice of $K$.
This proves the first statement.

We now turn to the second statement of the lemma.
Suppose that $x$ is close to some block of $u$, and let $j$ be the smallest index such that $x$ is close to $D_j$.
By the definition of closeness, $x$ lies in a face in $\mathcal F_j$ but in no face in $\mathcal F_1\cup\dots\cup\mathcal F_{j-1}$.
Since the loop on line~\ref{line:fill-loop} processes the blocks in the order $(k,k-1,\dots,1)$, the last replaced face that contains $x$ is therefore a face $F=F(K,v)\in\mathcal F_j$.

Let $i\in I$, and let $e$ be the $i$-edge at $x$.
We first consider $e$ right after the replacement of $F$.
If $i\in K$, then $e$ has exactly one endpoint in $F$, namely $x$.
Before the replacement, the face $F$ is certified (Observation~\ref{obs:well-defined}), so $e$ is certified and points into $F$ (Definition~\ref{def:family}).
Thus, the head of $e$ is $x$, that is, $e$ points into $x$.
Moreover, we have $x_i=v_i$, because $x\in F(K,v)$ and $i\in K$.
Hence $e$ points towards $v$, and, by observation~(a), it retains its direction and remains certified in the replacement.
If $i\in D_{\le j}\setminus K$, then $e$ is an edge in $F$, so it is certified and points towards $v$ by observation~(b).
If $i\in I^{u_j}$, then $e$ is an edge in $F$ and $i\notin D_{\le j}$, so by observation~(c), it has the direction and certification status of the $i$-edge at $x|_{I^{u_j}}$ in $B_{u_j}$.

Next, consider any face $F(K',v)$ that is replaced after $F$.
This face belongs to $\mathcal F_1\cup\dots\cup\mathcal F_j$, so~$K'\subseteq D_{\le j}$, and it does not contain $x$ by the choice of $F$.
By observation~(a), the edge $e$ therefore retains its direction in this replacement, and, if it is certified, it remains certified, since $e$ points toward $v$ if $i\in D_{\le j}$, as shown in the previous paragraph, and $i\notin K'$ otherwise.

Since $i\in I$ was arbitrary, the last two paragraphs describe all edges at $x$ in $B_u$.
For every~$i\in D_{\le j}$, the $i$-edge at $x$ is certified and points towards $v$.
For every $i\in I^{u_j}$, the $i$-edge at $x$ has the same direction as the $i$-edge at $x|_{I^{u_j}}$ in $B_{u_j}$, and it is certified if the latter is certified.
In particular, in~$B_u$, all edges at $x$ in coordinates of $D_1\cup\dots\cup D_j$ point towards $v$, and, in the remaining coordinates, the answer at $x$ coincides with that at $x|_{I^{u_j}}$ in $B_{u_j}$.

It remains to bound $\cert_{B_u}(x)$, for which we count the certified outgoing edges at $x$ in $B_u$ separately in the coordinates of $I^{u_j}$ and of $D_1\cup\dots\cup D_{j-1}$.
First, let $i\in I^{u_j}$ be such that the $i$-edge at $x|_{I^{u_j}}$ is a certified outgoing edge in $B_{u_j}$.
As just observed, the $i$-edge at $x$ is then certified in~$B_u$ and has the same direction, so it is outgoing at $x$.
Hence $x$ has at least $\cert_{B_{u_j}}(x|_{I^{u_j}})$ certified outgoing edges in coordinates of $I^{u_j}$.
Second, let $\ell\in\{1,\dots,j-1\}$.
Since $x$ is not close to $D_\ell$, it differs from $v$ in at least $m$ coordinates of $D_\ell$.
For each such coordinate $i$, the $i$-edge $e$ at $x$ is certified and $e$ points towards $v$,
so it is outgoing at $x$ since $v_i\neq x_i$.
Hence $x$ has at least $(j-1)m$ certified outgoing edges in coordinates of $D_1\cup\dots\cup D_{j-1}$.
Together, we obtain
\[
    \cert_{B_u}(x)\ge(j-1)m+\cert_{B_{u_j}}(x|_{I^{u_j}}),
\]
which proves the second statement.

To see the last two statements of the lemma, fix a vertex $x\in\cube{\{1,\ldots,d\}}$.
By definition, we can determine the route of $x$ using only the blocks and vertices chosen at the nodes along this route.
Moreover, by item~2, if the route continues from the root $r$ to a child $u$, then, in addition to these choices, we only need the answer at $x|_{I^u}$ in $B_u$ to determine the answer at $x$ in $B_r$.
Applying this argument successively, we obtain that the answer depends only on the random choices along the route.
\end{proof}

\subsection{Deep queries}

We now turn to proving the hardness of the constructed distribution.
Recall that the coordinate tree has depth at most $m$, so every route has length at most $m$.
We call a query \emph{deep} if the route of the queried vertex has length $m$.

We proceed in two steps.
First, we show that every vertex whose route has length less than $m$ has many certified outgoing edges.
Second, we show that any deterministic algorithm is unlikely to make a deep query within its first $mq$ queries.
At the end of this subsection, we show how these two results together establish the desired hardness of the constructed distribution and thus complete the proof of Proposition~\ref{lem:amplify}.

\begin{lemma}\label{lem:route-tree}
Let \(x\in\cube{\{1,\ldots,d\}}\), and let \(u\) be a node on the route of \(x\), with depth \(\ell\) and coordinate set \(I\).
Write \(B_r\) and \(B_u\) for the certified USOs assigned to the root \(r\) and to \(u\).
Then
\[
  \cert_{B_r}(x)\ \ge\ \frac{a(d-|I|)}{8}-\ell m+\cert_{B_u}(x|_I).
\]
If the route of \(x\) has length less than \(m\), then \(x\) has more than \(ad/8-2\sqrt n\) certified outgoing edges in \(B_r\).
\end{lemma}

\begin{proof}
We prove the inequality by induction on \(\ell\).
For \(\ell=0\), we have \(u=r\) and \(I=\{1,\ldots,d\}\), and both sides are equal.
Now let \(\ell\ge 1\) and assume the inequality holds for all nodes on the route of \(x\) with depth \(\ell-1\). 
In particular, the inequality then holds for the parent \(u'\) of \(u\).
Let \(I'\) denote the coordinate set of \(u'\), then the assumption yields
\begin{equation}\label{eq:ind_hypothesis}
    \cert_{B_r}(x)\ge a(d-|I'|)/8-(\ell-1)\,m+\cert_{B_{u'}}(x|_{I'}).
\end{equation}
Let $D_1^{u'},\dots,D_k^{u'}$ be the blocks of $u'$ (Definition~\ref{def:coordinate-tree}).
Since the route of $x$ continues from $u'$ to $u$, the node $u$ is the $j$-th child of $u'$, where $j$ is the smallest index such that $x|_{I'}$ is close to $D_j^{u'}$ (Definition~\ref{def:route-tree}).
Hence $I=I'\setminus(D_1^{u'}\cup\dots\cup D_j^{u'})$.
As every block has size $8m/a$ (Definition~\ref{def:coordinate-tree}), this gives $jm=a(|I'|-|I|)/8$.
We now apply the second case of Lemma~\ref{lem:node-pair} to $u'$ and $x|_{I'}$ and obtain
\[
    \cert_{B_{u'}}(x|_{I'})
    \geq(j-1)m+\cert_{B_u}(x|_I)
    =\frac{a(|I'|-|I|)}{8}-m+\cert_{B_u}(x|_I).
\]
Together with the induction hypothesis~\eqref{eq:ind_hypothesis}, this proves the inequality for $u$, completing the induction.

For the last statement, suppose that the route of $x$ has length less than $m$, and let $u$ be its last node.
Then the depth $\ell$ of $u$ equals the length of the route, so $\ell<m$.
We claim that $\cert_{B_u}(x|_I)>a|I|/8-\sqrt n$.
If $u$ is a leaf, then, since $\ell<m$, we have $|I|<8\sqrt n/a$ by Definition~\ref{def:coordinate-tree}, so the right-hand side is negative and the claim holds trivially.
Otherwise, the route ends at the non-leaf node $u$, so $x|_I$ is close to none of its blocks by Definition~\ref{def:route-tree}.
Since $u$ has~$k=\lfloor a|I|/(8m)\rfloor>a|I|/(8m)-1$ blocks, the first case of Lemma~\ref{lem:node-pair} gives
\[
    \cert_{B_u}(x|_I)\geq km>\frac{a|I|}{8}-m\geq\frac{a|I|}{8}-\sqrt n.
\]
Together with the inequality proved above, we obtain
\[
    \cert_{B_r}(x)
    \geq\frac{a(d-|I|)}{8}-\ell m+\cert_{B_u}(x|_I)
    >\frac{ad}{8}-\ell m-\sqrt n
    \geq\frac{ad}{8}-2\sqrt n,
\]
where the last inequality follows from $\ell m\leq m^2\leq\sqrt n$.
\end{proof}

We now turn to proving that any deterministic algorithm is unlikely to make a deep query within its first $mq$ queries.

\begin{lemma}\label{lem:amp-reaching-depth}
Any deterministic algorithm making at most \(mq\) queries to the root USO has probability at most \(2p(1+mn)\) of querying a vertex whose route has length \(m\).
\end{lemma}

\begin{proof}
Consider a deterministic algorithm \(\alg\) making at most \(mq\) queries.
In this proof, we say that a tree-node \(u\) is \emph{visited by a query} if the route of the queried vertex contains $u$. Moreover, we say that $u$ is \emph{consistent} if the first \(q\) queries visiting \(u\) also have their routes ending at \(u\).
The key ingredient of our proof is the following claim.

\emph{Claim.
Fix a node \(u\) and all random choices outside the subtree rooted at \(u\).
Then \(u\) is consistent with probability at least \(1-2p\).}

Before proving the claim, we argue how it implies the lemma.
Observe that, if every node is consistent, a query whose route ends in a node $u$ of depth $m$ requires at least \(q\) earlier queries to have a route ending at each of the \(m\) ancestors of $u$.
This would require at least \(mq+1\) queries, so a route of length $m$ can only occur within the first $mq$ queries if there is an inconsistent node.
It thus only remains to bound the probability that an inconsistency occurs within the first $mq$ queries.
If this happens, consider the first moment at which a node $u$ becomes inconsistent, i.e., when the route of one of the first $q$ queries visiting $u$ continues to a child of $u$.
Before this moment, at most $m$ nodes can have a visited child, since each of them must have been the endpoint of at least $q$ routes.
Since every node has at most $n$ children, the first inconsistency must therefore occur at one of the first $1+mn$ distinct nodes visited.
Thus, it suffices to bound the probability that one of the first \(1+mn\) distinct nodes visited becomes inconsistent within the first \(mq\) queries. 
Note that, by Lemma~\ref{lem:node-pair}, whether a given node \(u\) is the \(i\)-th distinct node visited depends only on the random choices outside its subtree. Hence, by the claim, each of the first \(1+mn\) distinct nodes visited is inconsistent with probability at most \(2p\), so, by the union bound, the probability that some of these nodes is inconsistent is at most \(2p(1+mn)\).

\bigskip
\emph{Proof of the claim.}
Fix a non-leaf node \(u\) with coordinate set \(I\) and all random choices outside its subtree.
Define the \emph{auxiliary USO} by replacing the subtree rooted at \(u\) with a single leaf carrying the certified USO \(A\) (sampled in line 4 of Algorithm~\ref{alg:fill-internal-node}).
Consider the first \(q\) vertices queried by \(\alg\) on the auxiliary USO whose routes contain \(u\).

Let us first describe the idea of the proof.
Recall that, for a fixed vertex $x$ whose route contains~$u$, its route ends at $u$ if and only if $x$ is close to none of the blocks.
In particular, this depends only on the random choices of the blocks $D_i$ of the coordinate tree and the vertex $v$ in $\construct(u)$, independently of the choice of $A$.
Since the answers in the auxiliary USO are independent of these random choices, $\alg$ cannot learn anything about them in the auxiliary run.
Using this, we show that, with high probability, when executing $\alg$ on the auxiliary USO, the first $q$ queried vertices whose routes contain $u$ are close to none of the blocks at $u$.
Thus, their routes in the original tree end at $u$.
Moreover, we show that, with high probability, both USOs give the same answers at these vertices.
Since the algorithm is deterministic, it therefore makes the same decisions on both USOs.
Together, we thus obtain that, with high probability, the routes of the first $q$ queries to the actual root USO that visit $u$ also end at $u$.

First, observe that the first $q$ queries visiting $u$ in the auxiliary USO can be viewed as an algorithm making at most $q$ queries to $A$, since queries whose route avoids $u$ can be answered using only the fixed random choices by Lemma~\ref{lem:node-pair}.
By hardness of the distribution of $A$, with probability at least $1-p$, each of these queried vertices, restricted to $I$, has more than $a|I|-2\sqrt n\geq a|I|/2$ certified outgoing edges in $A$.
We next establish the following concentration bound.

\emph{Concentration bound.
Fix an outcome of $A$ such that each of the first $q$ queried vertices visiting~$u$ in the auxiliary USO has at least $a|I|/2$ certified outgoing edges in $A$.
Then, with probability at least $1-p$ over the random choices of the blocks $D_i$ and the vertex $v$, each of these vertices has at least $m$ certified outgoing edges pointing towards $v$ in each block $D_i$.}

Before proving the concentration bound, let us argue how it implies the claim and thus the lemma.
The concentration bound implies that none of the queried vertices lies in any of the faces in~$\mathcal F_i$, for any $i$, since these faces have only $m-1$ free coordinates in $D_i$, whereas the queried vertices differ from $v$ in at least $m$ coordinates in $D_i$.
For the same reason, each queried vertex has a certified escape edge for each of these faces.
By Lemma~\ref{lem:place-faces}, the certified USO $A'$ obtained in line~6 of the algorithm thus gives the same answers as $A$ at these vertices.
Moreover, since the queried vertices are close to no block, it follows from Lemma~\ref{lem:node-pair} that the certified USO obtained after replacing the faces by the USOs of the children also gives the same answers as $A$ at these vertices.
To summarize, with probability at least $1-p$, the assumption of the concentration bound holds and, given it, with probability at least $1-p$, both USOs give the same answers at these vertices, so $\alg$ makes the same choices on them, and their routes in the original tree end at $u$.
Therefore, $u$ is consistent with probability at least $1-2p$.

\emph{Proof of the concentration bound.} Fix one of the queried vertices \(x\) and a block index \(j\).
Let \(X\) be the number of certified outgoing edges at \(x|_I\) in \(A\) whose coordinates lie in \(D_j\).
Since \(D_j\subseteq I\) is chosen uniformly at random, and at least $a|I|/2$ of the edges in $I$ are certified outgoing edges, we have $\E[X]\geq \frac{|D_j|}{|I|} \cdot \frac{a|I|}{2} = \frac{a|D_j|}{2}=4m$.
By a standard extension of the Chernoff bound to the distribution of $X$ (the hypergeometric distribution)~\cite[Theorem 2.10]{JansonLR2000}, we obtain
\[
 \Pr[X<3m]
    \le \Pr[X<(1-1/4)\E[X]]
    \le \exp\left(-\frac{(1/4)^2}{2}\E[X]\right)
    \le e^{-m/8}.
\]

Next, let \(X'\) count those of the \(X\) certified outgoing edges in \(D_j\) that point towards \(v\).
Since \(v\) is chosen uniformly at random and independently of \(D_j\), each of these edges independently points towards \(v\) with probability \(1/2\).
Thus, \(\E[X'\mid X]=X/2\), and, whenever $X\geq 3m$, the Chernoff bound~\cite[Theorem~2.1]{JansonLR2000} yields
\begin{align*}
    \Pr[X'\leq m\mid X\geq 3m]
    &\leq \Pr\left[X'\leq \left(1-\frac13\right)\E[X'\mid X]\;\middle|\;X\geq 3m\right]
    \leq \exp\left(-\frac{(\frac{1}{3})^2}{2}\cdot\frac{3m}{2}\right)
    =e^{-m/12}.
\end{align*}
Combining the two bounds, we obtain
\[
    \Pr[X'\leq m]
    \leq \Pr[X<3m]+\Pr[X'\leq m\mid X\geq 3m]
    \leq e^{-m/8}+e^{-m/12}
    \leq 2e^{-m/12}.
\]

Taking a union bound over at most \(q\) queried vertices and at most $n/8\leq n/2$ blocks, we obtain that each queried vertex has at least $m$ certified outgoing edges pointing towards $v$ in each block with probability at least
$1-q\cdot \frac{n}{2}\cdot 2e^{-m/12}
\geq 1-p$, where the inequality follows from \eqref{eq:amplify-error}.
This proves the concentration bound and thus completes the proof of the lemma.
\end{proof}

We are now ready to prove the hardness of the constructed distribution.

\begin{proof}[Proof of Proposition~\ref{lem:amplify}]
Fix \(d\in\{1,\ldots,n\}\) and consider the distribution of the certified USO assigned to the root and a deterministic algorithm \(\alg\).
By Lemma~\ref{lem:route-tree}, the route of a vertex with at most~\(ad/8-2\sqrt n\) certified outgoing edges has length \(m\).
By Lemma~\ref{lem:amp-reaching-depth}, the probability that \(\alg\) queries such a vertex within its first \(mq\) queries is at most \(2p(1+mn)\le n^2p\).
\end{proof}

Recall that in Section~\ref{sec:amplify} we showed that Proposition~\ref{lem:amplify} implies Theorem~\ref{thm:degree}.
This in turn implies our main result, Theorem~\ref{thm:main}, namely that no randomized algorithm can find the sink of every USO using polynomially many queries in expectation.

\subsection*{AI methodology}
We developed the result presented in this paper through iterative discussions
with ChatGPT 6.2 Astra and Claude Fable 5.2 on lower bounds for finding the sink of a USO.
Following these discussions, we verified and significantly simplified the arguments and prepared the exposition. 
We take full responsibility for the mathematical correctness of the arguments and the quality of the exposition.

\subsection*{Acknowledgements}

Júlia Baligács is funded by the European Union (ERC, CCOO, 101165139).
Views and opinions expressed are however those of the authors only and do not necessarily reflect those of the European Union or the European Research Council.
Neither the European Union nor the granting authority can be held responsible for them.

This work was supported in part by a grant of access to OpenAI models through the ChatGPT for Academic Researchers program.

\bibliographystyle{alpha}
\bibliography{SuperpolynomialUSO}

\newcommand{\etalchar}[1]{$^{#1}$}
\begin{thebibliography}{{Ope}26b}

\bibitem[BBHK26]{BBHK2026}
Eleon Bach, Alexander~E. Black, Sophie Huiberts, and Sean Kafer.
\newblock Beyond smoothed analysis: Analyzing the simplex method by-the-book.
\newblock In {\em Proceedings of the 58th Annual ACM Symposium on Theory of Computing (STOC)}, pages 222--233, 2026.

\bibitem[BFG{\etalchar{+}}24]{BFGSSW24}
Michaela Borzechowski, John Fearnley, Spencer Gordon, Rahul Savani, Patrick Schnider, and Simon Weber.
\newblock Two choices are enough for {P-LCPs}, {USOs}, and colorful tangents.
\newblock In {\em 51st International Colloquium on Automata, Languages, and Programming (ICALP)}, pages 32:1--32:18, 2024.

\bibitem[BFHS26]{BFHS26}
Eleni Batziou, John Fearnley, Alexandros Hollender, and Rahul Savani.
\newblock Finding the sink takes more time: an almost cubic lower bound for finding the sink of a {USO}.
\newblock \href{https://arxiv.org/abs/2612.31706}{arXiv:2612.31706}, 2026.

\bibitem[Bla25]{Black2025Pivots}
Alexander~E. Black.
\newblock Exponential lower bounds for many pivot rules for the simplex method.
\newblock In {\em Integer Programming and Combinatorial Optimization (IPCO)}, pages 86--99, 2025.

\bibitem[Bor87]{Borgwardt1987}
Karl~Heinz Borgwardt.
\newblock {\em The Simplex Method: A Probabilistic Analysis}, volume~1 of {\em Algorithms and Combinatorics}.
\newblock Springer, 1987.

\bibitem[BT97]{BertsimasTsitsiklis1997}
Dimitris Bertsimas and John~N. Tsitsiklis.
\newblock {\em Introduction to Linear Optimization}.
\newblock Athena Scientific, Belmont, MA, 1997.

\bibitem[CM91]{CohenMegiddo91}
Edith Cohen and Nimrod Megiddo.
\newblock Improved algorithms for linear inequalities with two variables per inequality.
\newblock In {\em Proceedings of the 23rd Annual ACM Symposium on Theory of Computing (STOC)}, pages 145--155, 1991.

\bibitem[Dan51]{Dantzig1951Simplex}
George~B. Dantzig.
\newblock Maximization of a linear function of variables subject to linear inequalities.
\newblock In Tjalling~C. Koopmans, editor, {\em Activity Analysis of Production and Allocation}, pages 339--347. John Wiley \& Sons, New York, 1951.

\bibitem[DFH23]{DFH2023}
Yann Disser, Oliver Friedmann, and Alexander~V. Hopp.
\newblock An exponential lower bound for {Zadeh}'s pivot rule.
\newblock {\em Mathematical Programming}, 199:865--936, 2023.

\bibitem[DH18]{DadushHuiberts2018}
Daniel Dadush and Sophie Huiberts.
\newblock A friendly smoothed analysis of the simplex method.
\newblock In {\em Proceedings of the 50th Annual ACM SIGACT Symposium on Theory of Computing (STOC)}, pages 390--403, 2018.

\bibitem[DHNV20]{DadushHuibertsEtAl20}
Daniel Dadush, Sophie Huiberts, Bento Natura, and L{\'a}szl{\'o}~A. V{\'e}gh.
\newblock A scaling-invariant algorithm for linear programming whose running time depends only on the constraint matrix.
\newblock In {\em Proceedings of the 52nd Annual ACM SIGACT Symposium on Theory of Computing (STOC)}, pages 761--774, 2020.

\bibitem[DKN{\etalchar{+}}24]{DadushEtAl24}
Daniel Dadush, Zhuan~Khye Koh, Bento Natura, Neil Olver, and L{\'a}szl{\'o}~A. V{\'e}gh.
\newblock A strongly polynomial algorithm for linear programs with at most two nonzero entries per row or column.
\newblock In {\em Proceedings of the 56th Annual ACM Symposium on Theory of Computing (STOC)}, pages 1561--1572, 2024.

\bibitem[DLMM26]{DLMM2026}
Yann Disser, Georg Loho, Matthew Maat, and Nils Mosis.
\newblock Lower bounds for ranking-based pivot rules.
\newblock In {\em 43rd International Symposium on Theoretical Aspects of Computer Science (STACS)}, pages 31:1--31:19, 2026.

\bibitem[DM23]{DisserMosis2023}
Yann Disser and Nils Mosis.
\newblock A unified worst case for classical simplex and policy iteration pivot rules.
\newblock In {\em 34th International Symposium on Algorithms and Computation (ISAAC)}, pages 27:1--27:17, 2023.

\bibitem[DNV20]{DadushNaturaVegh20}
Daniel Dadush, Bento Natura, and L{\'a}szl{\'o}~A. V{\'e}gh.
\newblock Revisiting {Tardos}'s framework for linear programming: Faster exact solutions using approximate solvers.
\newblock In {\em Proceedings of the 61st Annual IEEE Symposium on Foundations of Computer Science (FOCS)}, pages 931--942, 2020.

\bibitem[FFGL09]{FoniokFGL2009}
Jan Foniok, Komei Fukuda, Bernd G{\"a}rtner, and Hans-Jakob L{\"u}thi.
\newblock Pivoting in linear complementarity: Two polynomial-time cases.
\newblock {\em Discrete \& Computational Geometry}, 42(2):187--205, 2009.

\bibitem[FGKS14]{FGKS14}
Jan Foniok, Bernd G{\"a}rtner, Lorenz Klaus, and Markus Sprecher.
\newblock Counting unique-sink orientations.
\newblock {\em Discrete Applied Mathematics}, 163:155--164, 2014.

\bibitem[G{\"a}r02]{Gaertner02}
Bernd G{\"a}rtner.
\newblock The {Random-Facet} simplex algorithm on combinatorial cubes.
\newblock {\em Random Structures \& Algorithms}, 20(3):353--381, 2002.

\bibitem[GMR08]{GMR08}
Bernd G{\"a}rtner, Walter~D. Morris, Jr., and Leo R{\"u}st.
\newblock Unique sink orientations of grids.
\newblock {\em Algorithmica}, 51(2):200--235, 2008.

\bibitem[GS79]{GoldfarbSit1979}
Donald Goldfarb and William~Y. Sit.
\newblock Worst case behavior of the steepest edge simplex method.
\newblock {\em Discrete Applied Mathematics}, 1(4):277--285, 1979.

\bibitem[GS06]{GS06}
Bernd G{\"a}rtner and Ingo Schurr.
\newblock Linear programming and unique sink orientations.
\newblock In {\em Proceedings of the 17th Annual ACM-SIAM Symposium on Discrete Algorithms (SODA)}, pages 749--757, 2006.

\bibitem[GT16]{GT16}
Bernd G{\"a}rtner and Antonis Thomas.
\newblock The niceness of unique sink orientations.
\newblock In {\em Approximation, Randomization, and Combinatorial Optimization. Algorithms and Techniques (APPROX/RANDOM)}, pages 30:1--30:14, 2016.

\bibitem[GWW25]{GWW25}
Bernd G{\"a}rtner, Simon Weber, and Joel Widmer.
\newblock Realizability in {Matou{\v s}ek} unique sink orientations: Characterization and complexity gap.
\newblock {\em The Electronic Journal of Combinatorics}, 32(2):P2.7, 2025.

\bibitem[HLZ23]{HLZ2023}
Sophie Huiberts, Yin~Tat Lee, and Xinzhi Zhang.
\newblock Upper and lower bounds on the smoothed complexity of the simplex method.
\newblock In {\em Proceedings of the 55th Annual ACM Symposium on Theory of Computing (STOC)}, pages 1904--1917, 2023.

\bibitem[HZ16]{HZ16}
Thomas~Dueholm Hansen and Uri Zwick.
\newblock {Random-Edge} is slower than {Random-Facet} on abstract cubes.
\newblock In {\em 43rd International Colloquium on Automata, Languages, and Programming (ICALP)}, pages 51:1--51:14, 2016.

\bibitem[HZ26]{HZ26}
Thomas~Dueholm Hansen and Uri Zwick.
\newblock An improved randomized algorithm for finding sinks of acyclic unique sink orientations of the binary hypercube.
\newblock \href{https://arxiv.org/abs/2610.22546}{arXiv:2610.22546}, 2026.

\bibitem[Jer73]{Jeroslow1973}
Robert~G. Jeroslow.
\newblock The simplex algorithm with the pivot rule of maximizing criterion improvement.
\newblock {\em Discrete Mathematics}, 4(4):367--377, 1973.

\bibitem[J{\L}R00]{JansonLR2000}
Svante Janson, Tomasz {\L}uczak, and Andrzej Ruci{\'n}ski.
\newblock {\em Random Graphs}.
\newblock Wiley, 2000.

\bibitem[Kal92]{Kalai1992Simplex}
Gil Kalai.
\newblock A subexponential randomized simplex algorithm.
\newblock In {\em Proceedings of the 24th Annual ACM Symposium on Theory of Computing (STOC)}, pages 475--482, 1992.

\bibitem[Kha79]{Khachiyan79}
Leonid~G. Khachiyan.
\newblock A polynomial algorithm in linear programming.
\newblock {\em Soviet Mathematics Doklady}, 20(1):191--194, 1979.

\bibitem[KM72]{KleeMinty1972}
Victor Klee and George~J. Minty.
\newblock How good is the simplex algorithm?
\newblock In Oved Shisha, editor, {\em Inequalities {III}}, pages 159--175. Academic Press, New York, 1972.

\bibitem[Mat94]{Matousek94}
Ji{\v r}{\'\i} Matou{\v s}ek.
\newblock Lower bounds for a subexponential optimization algorithm.
\newblock {\em Random Structures \& Algorithms}, 5(4):591--607, 1994.

\bibitem[Meg83]{Megiddo83}
Nimrod Megiddo.
\newblock Towards a genuinely polynomial algorithm for linear programming.
\newblock {\em SIAM Journal on Computing}, 12(2):347--353, 1983.

\bibitem[Meg84]{Megiddo84}
Nimrod Megiddo.
\newblock Linear programming in linear time when the dimension is fixed.
\newblock {\em Journal of the ACM}, 31(1):114--127, 1984.

\bibitem[MS06]{MS06}
Ji{\v r}{\'\i} Matou{\v s}ek and Tibor Szab{\'o}.
\newblock {RANDOM EDGE} can be exponential on abstract cubes.
\newblock {\em Advances in Mathematics}, 204(1):262--277, 2006.

\bibitem[MSW96]{MSW1996}
Ji{\v r}{\'i} Matou{\v s}ek, Micha Sharir, and Emo Welzl.
\newblock A subexponential bound for linear programming.
\newblock {\em Algorithmica}, 16(4--5):498--516, 1996.

\bibitem[{Ope}26a]{OpenAI26LP}
{OpenAI}.
\newblock Strongly polynomial linear programming.
\newblock \href{https://github.com/openai/math/blob/main/preprints/Strongly-polynomial-linear-programming-November-24-2026/paper.pdf}{OpenAI Math Release preprint}, November 2026.

\bibitem[{Ope}26b]{OpenAI2026Diameter}
{OpenAI}.
\newblock Superpolynomial graph diameter of simple polytopes.
\newblock \href{https://github.com/openai/math/blob/main/preprints/Superpolynomial-graph-diameter-of-simple-polytopes-November-24-2026/paper.pdf}{OpenAI Math Release preprint}, November 2026.

\bibitem[Orl88]{Orlin88}
James~B. Orlin.
\newblock A faster strongly polynomial minimum cost flow algorithm.
\newblock In {\em Proceedings of the 20th Annual ACM Symposium on Theory of Computing (STOC)}, pages 377--387, 1988.

\bibitem[OV17]{OlverVegh17}
Neil Olver and L{\'a}szl{\'o}~A. V{\'e}gh.
\newblock A simpler and faster strongly polynomial algorithm for generalized flow maximization.
\newblock In {\em Proceedings of the 49th Annual ACM SIGACT Symposium on Theory of Computing (STOC)}, pages 100--111, 2017.

\bibitem[Sma98]{Smale98}
Steve Smale.
\newblock Mathematical problems for the next century.
\newblock {\em The Mathematical Intelligencer}, 20(2):7--15, 1998.

\bibitem[SS04]{SS}
Ingo Schurr and Tibor Szab{\'o}.
\newblock Finding the sink takes some time: An almost quadratic lower bound for finding the sink of unique sink oriented cubes.
\newblock {\em Discrete \& Computational Geometry}, 31(4):627--642, 2004.

\bibitem[ST04]{SpielmanTeng2004}
Daniel~A. Spielman and Shang-Hua Teng.
\newblock Smoothed analysis of algorithms: Why the simplex algorithm usually takes polynomial time.
\newblock {\em Journal of the ACM}, 51(3):385--463, 2004.

\bibitem[SW78]{StickneyWatson78}
Alan Stickney and Layne Watson.
\newblock Digraph models of {Bard}-type algorithms for the linear complementarity problem.
\newblock {\em Mathematics of Operations Research}, 3(4):322--333, 1978.

\bibitem[SW01]{SW}
Tibor Szab{\'o} and Emo Welzl.
\newblock Unique sink orientations of cubes.
\newblock In {\em Proceedings of the 42nd Annual IEEE Symposium on Foundations of Computer Science (FOCS)}, pages 547--555, 2001.

\bibitem[Tar86]{Tardos86}
{\'E}va Tardos.
\newblock A strongly polynomial algorithm to solve combinatorial linear programs.
\newblock {\em Operations Research}, 34(2):250--256, 1986.

\bibitem[Tes04]{Tes04}
Stefano Tessaro.
\newblock Randomized algorithms to locate the sink in low dimensional unique sink orientations of cubes.
\newblock Semester project, ETH Z{\"u}rich, 2004.

\bibitem[V{\'e}g14]{Vegh14}
L{\'a}szl{\'o}~A. V{\'e}gh.
\newblock A strongly polynomial algorithm for generalized flow maximization.
\newblock In {\em Proceedings of the 46th Annual ACM Symposium on Theory of Computing (STOC)}, pages 644--653, 2014.

\bibitem[VY96]{VavasisYe96}
Stephen~A. Vavasis and Yinyu Ye.
\newblock A primal-dual interior point method whose running time depends only on the constraint matrix.
\newblock {\em Mathematical Programming}, 74(1):79--120, 1996.

\bibitem[Yao77]{Yao77}
Andrew Chi-Chih Yao.
\newblock Probabilistic computations: Toward a unified measure of complexity.
\newblock In {\em Proceedings of the 18th Annual IEEE Symposium on Foundations of Computer Science (FOCS)}, pages 222--227, 1977.

\end{thebibliography}

\end{document}